# Symmetry-selective Floquet engineering of multiple band inversions in two dimensions

Sangmin Lee[1,2], Miyoung Kim[1], Philip Kim[2,3], and Young-Kyun Kwon[3,4,*]

[1]*Department of Materials Science & Engineering and Research Institute of Advanced Materials, Seoul National University, Seoul, 08826, Republic of Korea*

[2]*Department of Physics, Harvard University, Cambridge, MA 02138, USA*

[3]*Department of Physics and International Research Institute for Quantum Materials, Kyung Hee University, Seoul, 02447, Republic of Korea*

[4]*Department of Information Display and Research Institute for Basic Sciences, Kyung Hee University, Seoul, 02447, Republic of Korea*

*Corresponding author. E-mail: ykkwon@khu.ac.kr

## Abstract

Rotating the axis of linear polarization by 90° can change the $\mathbb{Z}_2$ index $\nu$ of Floquet bands without changing the light intensity or frequency. We predict this effect in a single quintuple layer of $In_2Te_3$ using first-principles Floquet calculations. Its equilibrium bands are inverted at three $M$ points related by threefold rotation ($\nu = 1$). An off-resonant linearly polarized field lifts their equivalence while preserving Floquet time-reversal symmetry. Over a finite range of amplitudes, two inversions remain for one polarization direction ($\nu = 0$) but only one for the orthogonal direction ($\nu = 1$). At 45°, the inversions are removed successively, giving reentrant $\mathbb{Z}_2$ transitions, $\nu = 1 \rightarrow 0 \rightarrow 1 \rightarrow 0$. Circularly polarized light breaks time-reversal symmetry but retains the threefold symmetry, yielding Chern number $C = \pm 3$; elliptical polarization lifts it, allowing $|C| = 1$ or $2$. Reversing the handedness reverses the sign of $C$.

# Introduction

The possibility of changing the topology of electronic bands with light has attracted considerable interest in Floquet engineering [1–6]. Early predictions of a photoinduced Hall effect in graphene [7] and a Floquet topological insulator in semiconductor quantum wells [8] were followed by experimental observations of Floquet–Bloch states on the surface of $Bi_2Se_3$ [9] and a light-induced anomalous Hall effect in graphene [10]. Theoretical studies of graphene and transition-metal dichalcogenides have further shown how hybridization between photon-dressed bands can open topologically nontrivial gaps and give rise to chiral edge states [11–13]. More recently, a transient topological state was observed in SnTe under near-resonant excitation and attributed to a light-induced band inversion [14].

The polarization of light plays a central role in determining the symmetry of the Floquet bands. In a crystal with time-reversal symmetry, a monochromatic linearly polarized field preserves this symmetry up to a shift of the time origin, allowing the Floquet bands in two dimensions to retain a $\mathbb{Z}_2$ classification [15,16]. Circularly and elliptically polarized fields break this symmetry and can give rise to a nonzero Chern number [16,17]. First-principles calculations for a number of two-dimensional materials have predicted light-induced quantum anomalous Hall phases with Chern numbers that depend on the intensity, frequency, handedness, and ellipticity of the incident light [18–22]. Even for linear polarization, the orientation of the electric field relative to the crystal axes can have a pronounced effect on the band structure. On a honeycomb lattice, for example, a high-frequency field renormalizes the hopping amplitudes differently along the three bond directions, causing the Dirac points to move and eventually merge at a time-reversal-invariant momentum [23]. Under strong low-frequency driving, the direction in which the Dirac points move can itself be controlled by rotating the polarization axis [24]. In black phosphorus, time- and angle-resolved photoemission measurements have revealed a much stronger Floquet band renormalization for light polarized along the armchair direction than along the zigzag direction [25].

Whether band gaps at different points in the Brillouin zone close at the same field amplitude depends on the symmetry that relates them. The $K$ and $K'$ valleys, for instance, are related by time reversal and can therefore respond differently to circularly polarized light of a given handedness [13,19]. The same light at normal incidence, however, preserves the rotational symmetry of the Floquet spectrum, so that gap closings at momenta related by a crystal rotation occur simultaneously [20,22]. In trigonal bismuthene, threefold-related band inversions around $\Gamma$ give rise to a phase with $|C| = 3$. Tilting the incident beam breaks the threefold symmetry and allows an intermediate phase with $C = -1$ to appear [22]. Linearly polarized light offers a different possibility. Even at normal incidence, it can break the rotational symmetry of the crystal without breaking time-reversal symmetry. If several symmetry-related band inversions are already present in equilibrium, can the direction of linear polarization determine which of them are removed first and, consequently, which topological phases the system passes through as the field strength increases?

This possibility is particularly transparent in two-dimensional hexagonal systems. Whereas the $K$ and $K'$ valleys underpin much of the familiar physics of graphene and transition-metal dichalcogenides [26–30], the three $M$ points are distinct time-reversal-invariant momenta (TRIM) related by threefold rotation. For an inversion-symmetric, time-reversal-invariant insulator, the Fu–Kane criterion determines the $\mathbb{Z}_2$ index [31–33]. The equilibrium $\mathbb{Z}_2$ index records only the parity of the number of inversions; it does not retain how many symmetry-related inversions contribute. Periodic driving can lift their equivalence and thereby make their number, order, and symmetry selectivity directly consequential.

Here, we show that multiple band inversions enable systematic control of Floquet topology through three independent optical parameters: the overall drive amplitude, the in-plane polarization azimuth, and the signed ellipticity, the last of which encodes both the relative phase between the field components and the optical handedness. Because the inversions are already present in equilibrium, none has to be created through a photon resonance: an off-resonant drive suffices, and for linear polarization the critical amplitudes in this regime depend only weakly on the photon energy (Supplementary Methods). We use a quintuple-layer $In_2Te_3$ monolayer because its $C_3$-symmetric hexagonal lattice provides three symmetry-related M-point inversions in a minimal material setting. The structural motif is experimentally motivated by a pressure-induced layered $Bi_2Te_3$-type $In_2Te_3$ phase that remains metastable after decompression [34].

Beyond this structural precedent, stoichiometric $In_2Te_3$ has been grown as few-layer CVD films [35], ultrathin cubic $\alpha$-$In_2Te_3$ nanoplates [36], MBE films on h-BN [37], and epitaxial films as thin as 2.7 nm on Si(111) [38]. These studies establish the synthetic accessibility of ultrathin $In_2Te_3$ but involve cubic or finite-thickness phases and do not demonstrate the inversion-symmetric single quintuple layer considered here. The broader indium-telluride family further exhibits pronounced structural polymorphism and stacking control: epitaxially grown InTe hosts distinct polytypes and both trigonal-prismatic and trigonal-antiprismatic coordination environments [39,40], while theoretical studies identify unconventional hidden Rashba physics and coexisting strong and crystalline topological phases in related InTe structures [41,42]. Together, these results support indium tellurides as an experimentally accessible and structurally versatile platform, although direct realization of the specific monolayer polymorph studied here remains to be demonstrated. In this monolayer, linear polarization selectively removes band inversions while preserving generalized Floquet time-reversal symmetry. Circular and elliptical polarization can induce Chern phases. The magnitude of the Chern number depends on the drive amplitude and ellipticity and, for elliptical polarization, on the orientation of the major axis. Reversing the handedness reverses its sign.

## Results and Discussion

The equilibrium properties were obtained from density functional calculations with spin-orbit coupling, performed with VASP [43] using the Perdew–Burke–Ernzerhof functional [44] and a $19 \times 19 \times 1$ Monkhorst–Pack mesh [45]. A tight-binding Hamiltonian in a basis of maximally localized Wannier functions for the In $s$ and Te $p$ orbitals was constructed with WANNIER90 [46], and the periodically driven system was described by the corresponding Floquet Hamiltonian in photon space, truncated at $|q| \leq 1$. The photon energy, $\hbar\omega = 11$ eV, exceeds the bandwidth of the Wannier model ($\approx 8.0$ eV), so the drive is off-resonant within this model. Topological invariants were evaluated from the Wilson-loop evolution of Wannier charge centers with WannierTools [47], and edge spectral functions were calculated using the iterative Green-function method [48]. Computational details, polarization conventions, convergence tests, and the corresponding field strengths are given in the Supplementary Methods.

### *Multiple band inversions*

The monolayer $In_2Te_3$ structure considered in this work is a hexagonal van der Waals layer composed of a quintuple layer with alternating Te and In atomic planes, as shown in Fig. 1(a,b). The coexistence of inversion symmetry and time-reversal symmetry (TRS) yields PT symmetry and therefore enforces double degeneracy of the bands when spin-orbit coupling (SOC) is included, as seen in the electronic band structure in Fig. 1(c). A notable feature of this monolayer is that band inversion occurs at each of the three symmetry-related $M$ points, which are TRIM. In two dimensions there are four TRIM points in total, corresponding in the hexagonal Brillouin zone to the $\Gamma$ point and three symmetry-related $M$ points. Because inversion symmetry is present, parity is well defined, and the products of parity eigenvalues over the occupied Kramers pairs at the four TRIM are found to be $\delta(\Gamma), \delta(M_1), \delta(M_2), \delta(M_3) = (+1, -1, -1, -1)$. According to the Fu–Kane formula, $(-1)^{\nu} = \prod_{i=1}^{4} \delta(\Lambda_i)$, this yields a nontrivial $\mathbb{Z}_2$ invariant with $\nu = 1$ [33]. This conclusion is further supported by the evolution of the Wannier charge centers (WCCs) shown in Fig. 1(d), whose branches exhibit partner switching between the time-reversal-invariant endpoints.

The optimized in-plane lattice constant and quintuple-layer thickness are 4.28 Å and 7.08 Å, respectively. With SOC included, the global band gap and the local inverted gap at $M$ are $-300$ meV and 115 meV, respectively.

The negative value indicates that the conduction-band minimum near $M$ lies below the valence-band maximum near $\Gamma$, so that the equilibrium monolayer is semimetallic. The direct gap nevertheless remains open throughout the Brillouin zone, with a minimum value of 62 meV, separating the occupied manifold from the higher bands at every $\boldsymbol{k}$; all topological invariants discussed below refer to this isolated occupied manifold, and the edge states in Fig. 1(e) reside in the local gap around $M$.

As a consequence of this nontrivial topology, edge states are expected to emerge, as shown in Fig. 1(e). Because band inversion occurs at all three $M$ points, three inversion-derived pairs of edge-state branches are initially visible. In the edge Brillouin zone for an edge formed along the armchair direction, the $\Gamma$ point corresponds to the projection of one bulk $M$ point, whereas the $M$ point corresponds to the projection of the other two bulk $M$ points. Accordingly, one pair of edge states appears near $\Gamma$, while two pairs appear near $M$. This correspondence between the bulk TRIM points and the edge states is illustrated in the bulk and edge Brillouin zones in Fig. 1(f). Near $M$, the two pairs of edge states undergo an avoided crossing away from the edge TRIM point $M$, which opens a gap. In contrast, the single pair of edge states near $\Gamma$ crosses only at the other edge TRIM point, $\Gamma$, where the crossing is protected by TRS and therefore remains gapless. As a result, only one gapless Kramers pair survives within the bulk gap, forming the protected helical edge state. This is fully consistent with the nontrivial $\mathbb{Z}_2$ topology.

### *Polarization direction and the sequence of band inversions*

The three $M$ points are symmetry-equivalent in equilibrium and therefore share the same local dispersion. For a fixed normal-incidence geometry, rotating the in-plane driving field relative to the crystal axes selectively lowers the crystal symmetry. We first consider linearly polarized light along the $x$ axis ($\theta = 0°$). The optically driven bands are obtained from a Wannier-based Floquet Hamiltonian with a time-dependent vector potential, as detailed in the Supplementary Methods. As the drive amplitude $eA/\hbar$ increases, the gap at one $M$ point closes at $eA/\hbar = 0.109$ $Å^{-1}$, whereas the gaps at the other two $M$ points close simultaneously at $eA/\hbar = 0.177$ $Å^{-1}$ [Fig. 2(a)]. The system therefore evolves from a nontrivial $\mathbb{Z}_2$ phase ($\nu = 1$) to an intermediate trivial phase ($\nu = 0$) with two remaining inversions and finally to a fully trivial phase ($\nu = 0$). The WCC results in Supplementary Fig. S1 confirm both $\nu = 0$ assignments.

At this stage, edge-state pairs associated with the two remaining inverted $M$ points still persist. As shown in Fig. 2(b), the edge momenta at which these states appear depend on the edge orientation. For the $110$ ($\bar{1}20$) edge, the inverted band at the bulk $M_1$ ($M_3$) point is projected onto the edge $M$ ($\Gamma$) point, forming one pair of edge states, while the inverted band at the bulk $M_3$ ($M_1$) point is projected onto the edge $\Gamma$ ($M$) point, forming another pair. As shown in Fig. 2(c), this gives an even number of edge-state pairs, consistent with the trivial bulk index $\nu = 0$. By contrast, for the $\bar{2}10$ edge, the two inverted bands at $M_1$ and $M_3$ are both projected onto $M$, so that two edge-state pairs appear at the same edge TRIM point. Because the optically driven bulk phase has $\nu = 0$, these states are not topologically protected, which explains the gap opening in the edge spectrum along the $\bar{2}10$ direction [Fig. 2(d)].

The polarization direction determines which inversions are removed first. For linear polarization along the $y$ axis ($\theta = 90°$), two $M$-point inversions are removed first, at $eA/\hbar = 0.122$ $Å^{-1}$, and the third is removed only at 0.295 $Å^{-1}$ (Supplementary Fig. S2), producing an intermediate nontrivial $\mathbb{Z}_2$ phase ($\nu = 1$). Thus, for $0.109 < eA/\hbar < 0.295$ $Å^{-1}$, except at the gap-closing amplitudes 0.122 and 0.177 $Å^{-1}$, rotating the polarization axis by 90° from $x$ to $y$ at fixed amplitude and photon energy switches the $\mathbb{Z}_2$ index from $\nu = 0$ to $\nu = 1$.

At the lower-symmetry angle $\theta = 45°$, no two $M$ points remain equivalent, and the three inversions are removed one by one: at $M_3$ for $eA/\hbar = 0.112$ $Å^{-1}$, at $M_2$ for 0.140 $Å^{-1}$, and at $M_1$ for 0.238 $Å^{-1}$ [Fig. 3(a)]. Because each gap closing changes the parity of the number of inverted $M$ points, the $\mathbb{Z}_2$ index follows the reentrant sequence $\nu = 1 \rightarrow 0 \rightarrow 1 \rightarrow 0$. The first intermediate phase, with two remaining inversions, is trivial [Fig. 3(b,c)], whereas the second, with a single remaining inversion, is again nontrivial [Fig. 3(d,e)]. The number of inversion-derived edge-state pairs decreases at each transition (Supplementary Fig. S3). In periodically driven lattice models, oscillations of the Bessel functions that renormalize the hopping amplitudes can drive a series of topological transitions [49,50]. The reentrance here has a different origin. Although the drive renormalizes the hoppings in the same way (Supplementary Methods), all three gaps close at $eAa/\hbar \leq 1.02$ (where $a$ is the lattice constant), well below the first zero of $J_0$ (2.40). Each gap closes only once [Fig. 3(a)], so the number of inverted $M$ points decreases monotonically: $3 \rightarrow 2 \rightarrow 1 \rightarrow 0$. The index returns to $\nu = 1$ not because a lost inversion reappears, but because removing the inversion at $M_2$ leaves only $M_1$ inverted.

## *Phase difference and the Chern number*

Under linearly polarized driving, the relevant Floquet bands remain doubly degenerate throughout the calculations. As a result, when an inverted band is restored to the normal ordering, the two degenerate branches return together, so that the driven system realizes only phases classified by a $\mathbb{Z}_2$ invariant. In this sense, the system behaves similarly to an ordinary Bloch system with preserved TRS. This behavior is closely related to the use of linearly polarized light, suggesting that the band degeneracy may be controlled by tuning the phase of the incident light. In a periodically driven system, time reversal reverses the sign of time, $t \rightarrow -t$, but one must also account for the fact that shifting the time origin by a constant simply corresponds to a different Floquet gauge. Accordingly, the relevant symmetry condition is not the conventional static TRS itself, but a generalized Floquet time-reversal symmetry (Floquet TRS) defined by the existence of a constant $\tau_0$ such that $\Theta\, H(\boldsymbol{k}, \mathrm{t})\, \Theta^{-1} = H(-\boldsymbol{k}, -\mathrm{t} + \tau_0)$. When such a time shift exists, the driven system effectively preserves TRS in the Floquet sense; otherwise, this generalized TRS is broken [15].

To clarify this point, we further analyzed the conditions under which Floquet TRS is lost, as summarized in Supplementary Note 2. The key result is that, for light described by the vector potential $\boldsymbol{A}(\mathrm{t}) = (A_x \cos(\omega \mathrm{t} + \phi_x), A_y \cos(\omega \mathrm{t} + \phi_y))$, Floquet TRS is preserved if and only if $A_x A_y \sin(\Delta\phi) = 0$, or equivalently $\chi = 0$, where $\Delta\phi = \phi_y - \phi_x$. When $A_x A_y \neq 0$, this condition reduces to $\Delta\phi = m\pi$, with $m \in \mathbb{Z}$. Thus, linearly polarized light, including the cases $A_x = 0$ or $A_y = 0$, preserves Floquet TRS, in full agreement with the results discussed above. The same phase condition was obtained earlier for a periodically driven honeycomb model [16]. By contrast, circularly polarized light corresponds to $\Delta\phi = \pm\frac{\pi}{2}$ with nonzero amplitudes $A_x = A_y$, while unequal nonzero amplitudes give elliptical polarization; both cases break Floquet TRS. The optical handedness is characterized by $\chi = A_x A_y \sin(\Delta\phi)$, which changes sign when the handedness of the drive is reversed. For the drives considered here, it is convenient to combine the handedness with the axis ratio of the polarization ellipse into a signed ellipticity $\eta = \mathrm{sgn}(\chi) A_{\mathrm{min}} / A_{\mathrm{maj}}$, where $A_{\mathrm{maj}}$ and $A_{\mathrm{min}}$ are the major- and minor-axis amplitudes; $\eta = 0$ for linear polarization and $|\eta| = 1$ for circular polarization. Together with the overall amplitude $eA/\hbar$ and the azimuth $\theta$ of the major axis, $\eta$ fully specifies the drive (Table 1).

This provides a route to realizing a topological phase classified by the Chern number $C$. Under circularly polarized illumination, the double degeneracy of the bulk bands is lifted and the bands split, as shown in Fig. 4(a). As the drive amplitude increases, the restoration of the normal band ordering proceeds sequentially within the two split branches that originate from the originally doubly degenerate inverted bands. Because the degeneracy has already been lifted, one branch is restored first while the other remains inverted. Owing to the preserved $C_3$ symmetry, this first restoration occurs simultaneously at all three $M$ points, leading to an intermediate Chern phase. As schematically shown in Fig. 4(b), this corresponds to the case where only one branch of the split inverted bands remains inverted at each $M$ point. Consequently, the system develops chiral edge states. As shown in Fig. 4(c), this intermediate phase hosts three chiral edge states: one at $\Gamma$ and two at $M$. The three co-propagating modes imply $|C| = 3$, as confirmed independently by the WCC calculation in Fig. 4(d). Upon further increasing the drive amplitude, the remaining split branch is also restored at all three $M$ points, and the system eventually becomes topologically trivial. A $|C| = 3$ phase of related origin was recently predicted for trigonal bismuthene under circularly polarized light [22].

The WCC spectrum in Fig. 4(d) makes this result explicit: the hybrid Wannier centers exhibit a net winding of three over one traversal of the Brillouin zone, giving $|C| = 3$, while the winding direction fixes the sign of $C$. The $|C| = 3$ phase persists over the drive-amplitude range $eA/\hbar$ = 0.0982–0.1010 $\text{Å}^{-1}$. Within this interval, the quasienergy gap protecting this phase reaches a maximum of 2.2 meV; its value at $eA/\hbar = 0.100\ \text{Å}^{-1}$ is 1.3 meV.

## *Control of the Chern-number magnitude and sign*

Elliptical polarization breaks both threefold rotation symmetry and Floquet time-reversal symmetry. The orientation of the major axis determines which split branches return to normal band ordering first. In the two cases shown in Fig. 5, $\theta = 0°$ at $eA/\hbar = 0.0841\ \text{Å}^{-1}$ yields $|C| = 1$, whereas $\theta = 90°$ at $eA/\hbar = 0.0907\ \text{Å}^{-1}$ yields $|C| = 2$. In the first case, one branch has returned to normal ordering at $M_2$ alone. In the second, this occurs at both $M_1$ and $M_3$ [Fig. 5(a,b)].

The WCC flow in Fig. 5(c,d) confirms that the corresponding Chern numbers are $|C| = 1$ and $|C| = 2$, respectively. Accordingly, one and two chiral edge states emerge in the two cases. Representative edge spectra for the $\bar{2}10$ edge are shown in Fig. 5(e,f). Because the elliptical drive breaks the $C_3$ symmetry of the crystal, the distribution of chiral edge states depends on the edge orientation. In the $|C| = 1$ case shown in Fig. 5(a), the $110$ and $\bar{1}20$ edges host one chiral edge state at $M$, whereas the $\bar{2}10$ edge hosts one chiral edge state at $\Gamma$. In the $|C| = 2$ case shown in Fig. 5(b), the $110$ and $\bar{1}20$ edges host one chiral edge state at $\Gamma$ and another at $M$, while the $\bar{2}10$ edge hosts two chiral edge states at $M$. The detailed edge-state distributions for all three edge orientations are presented in Supplementary Figs. S4 and S5.

The sign of the Chern number is controlled by optical handedness. Reversing the relative phase, $\Delta\phi = +\pi/2 \leftrightarrow -\pi/2$, reverses the handedness $\chi$ and maps $C$ to $-C$, as derived in Supplementary Note 3. With the sign convention used for the WCC winding in Fig. 5, the phases in panels (a) and (b) have $C = +1$ and $C = -2$, respectively. This relation is directly confirmed by reversing only $\Delta\phi$ while keeping all other driving parameters fixed: the phases in Fig. 5(a) and (b) then acquire $C = -1$ and $+2$, respectively, accompanied by reversed WCC winding directions (Supplementary Fig. S6).

## Conclusion

In conclusion, we establish a symmetry-selective strategy for Floquet engineering in two-dimensional systems with multiple band inversions. As summarized in Table 1, the drive amplitude, polarization azimuth, and signed ellipticity jointly control the symmetry of the driven Hamiltonian, the sequence of inversion removal, and the resulting topological invariants. In quintuple-layer $In_2Te_3$, these controls connect an equilibrium $\mathbb{Z}_2$ phase to trivial and chiral Floquet phases with Chern-number magnitudes of 1, 2, and 3. Under linear polarization, a 90° rotation of the polarization axis can switch the $\mathbb{Z}_2$ index at fixed amplitude. At 45°, the index follows the reentrant sequence $\nu = 1 \rightarrow 0 \rightarrow 1 \rightarrow 0$ because each successive gap closing changes the parity of the number of remaining inversions. Reversing the sign of $\eta$ at fixed amplitude and azimuth reverses the Chern number. The central mechanism depends on inversion multiplicity and symmetry rather than on a single material-specific band feature, suggesting a design principle for other systems with several symmetry-related inverted gaps. Establishing the stability of the proposed monolayer and the robustness of the phase diagram under experimentally realistic driving will be important next steps.

**Supporting Information:** Computational methods (Supplementary Methods); Floquet–Bloch formulation (Supplementary Note 1); phase difference and Floquet time-reversal symmetry (Supplementary Note 2); handedness reversal and the sign of the Chern number (Supplementary Note 3); Wannier-charge-center evolution, Floquet band structures, and edge spectra for additional driving conditions (Supplementary Figs. S1–S6); comparison of DFT and Wannier-interpolated band structures (Supplementary Fig. S7); convergence with respect to the photon-sector cutoff (Supplementary Fig. S8); and photon-energy dependence of the critical amplitudes (Supplementary Fig. S9) (PDF)

## Acknowledgments

We thank Bumki Min (KAIST) for fruitful discussions on the optical driving conditions and polarization conventions. This work was supported by the National Research Foundation of Korea (NRF) grant funded by the Korean government (MSIT) (RS-2022-NR069250, RS-2024-00416976, and RS-2025-25457100). P.K. acknowledges support from the Kyung Hee University Eminent Scholar Program. Part of the computational work was carried out using the resources of the KISTI Supercomputing Center (KSC-2024-CRE-0211 and KSC-2024-CRE-0540).

**Use of AI-assisted tools:** ChatGPT Edu (GPT-5.4 Thinking, OpenAI) was used as a writing aid in preparing the original draft, including polishing its English. Claude Fable 5.2 (Anthropic) was used during editing to search the literature for related work and to check the manuscript and Supporting Information for errors, internal inconsistencies, and inaccurate citations. No AI tool was used to generate or analyze data, to perform the calculations, or to produce figures. The authors examined all AI-assisted text, verified the physical statements against their own calculations and the references against the original publications, and take full responsibility for the content.

## Author Contributions

S.L. and Y.-K.K. conceived and conducted the study, developed the methods, and validated the results. S.L. wrote the code, curated the data, prepared the figures, and drafted the manuscript. M.K., P.K., and Y.-K.K. supervised the research. Y.-K.K. coordinated the project and secured funding and computational resources. All authors analyzed the results, reviewed the draft, and revised the manuscript.

**Notes:** The authors declare no competing financial interest.

**Data availability:** All data supporting our conclusions are in the article or its Supporting Information.

# Figures and Table

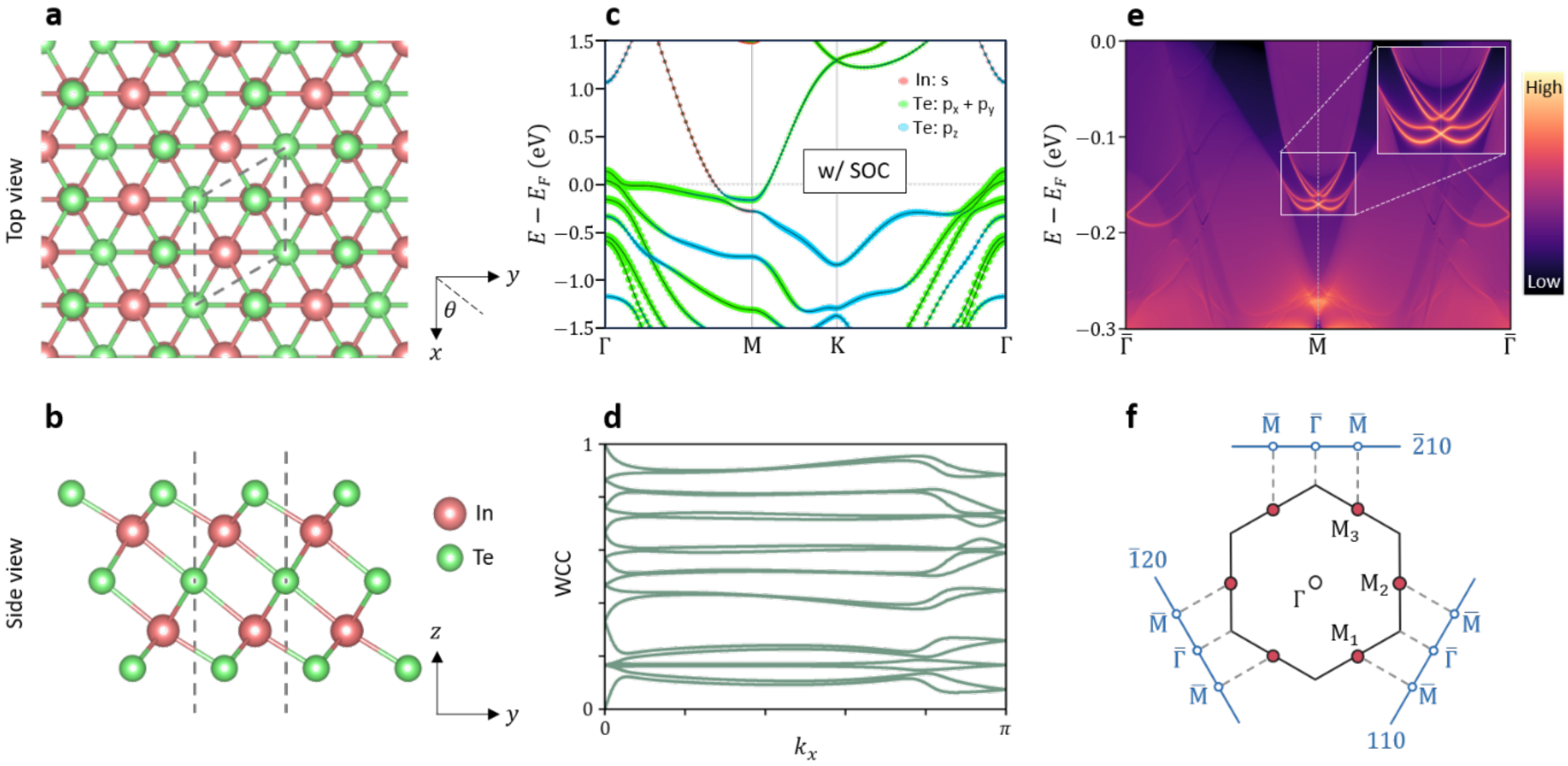

**Figure 1 Multiple band inversions in monolayer $In_2Te_3$.** (a) Top view of the monolayer $In_2Te_3$ structure. The dashed rhombus indicates the primitive unit cell. The angle $\theta$ denotes the in-plane polarization angle measured with respect to the crystal axes. (b) Side view of the monolayer structure, showing the quintuple-layer stacking of alternating Te and In atomic planes. (c) Electronic band structure with spin-orbit coupling, showing band inversion at the three symmetry-related $M$ points. (d) Wannier charge-center (WCC) evolution showing partner switching and confirming the nontrivial $\mathbb{Z}_2$ topology. (e) Edge spectral function for a representative armchair edge of the pristine monolayer, exhibiting helical edge states. The $110$, $\bar{1}20$, and $\bar{2}10$ armchair edges are related by $C_3$ symmetry and are equivalent in the absence of driving. (f) Schematic illustration of the bulk and edge Brillouin zones, showing the projection of the bulk $M$ points onto the edge momenta. Red $M$ points indicate the bulk momenta where band inversion is present. The Brillouin-zone orientation is aligned with the crystal orientation in (a), so that the in-plane polarization angle $\theta$ is defined consistently throughout the paper.

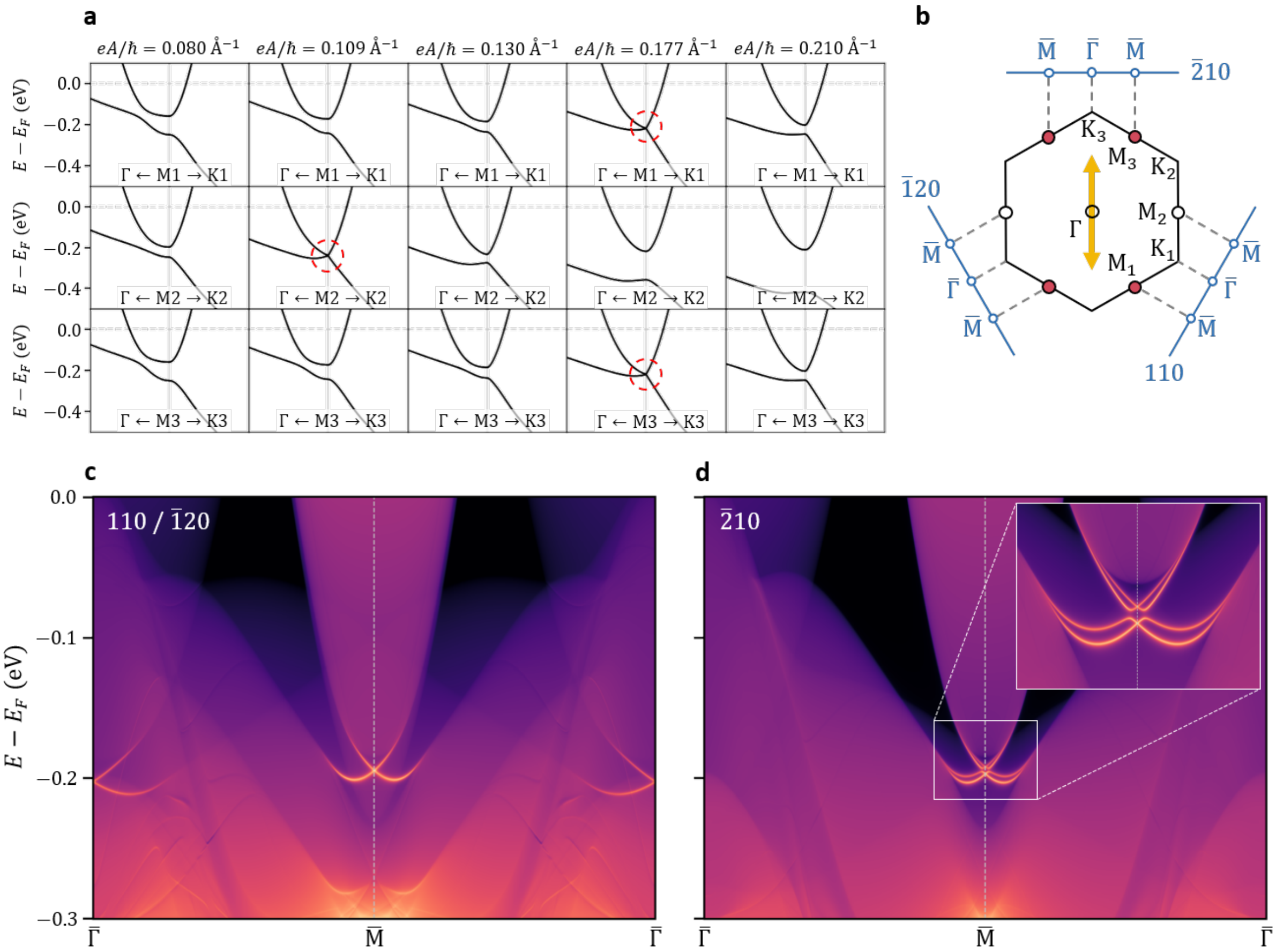

**Figure 2 Symmetry-selective lifting of band inversions under linearly polarized light.** (a) Evolution of the bulk Floquet band structure under linearly polarized light with $\theta = 0$. The band dispersions are shown along the $\Gamma \leftarrow M_i \rightarrow K_i$ paths for the three symmetry-related $M$ points. As the drive amplitude $eA/\hbar$ increases, the band inversion at one $M$ point is lifted first, followed by the simultaneous lifting of the remaining two. The red dashed circles mark the critical points at which the conduction and valence bands touch during the removal of band inversion. (b) Schematic illustration of the bulk and edge Brillouin zones for the intermediate phase in which one of the three $M$-point band inversions has been removed, while the other two remain inverted. (c,d) Edge spectral functions for this intermediate trivial phase ($v = 0$) for the (c) $110/\bar{1}20$ edges and (d) the $\bar{2}10$ edge.

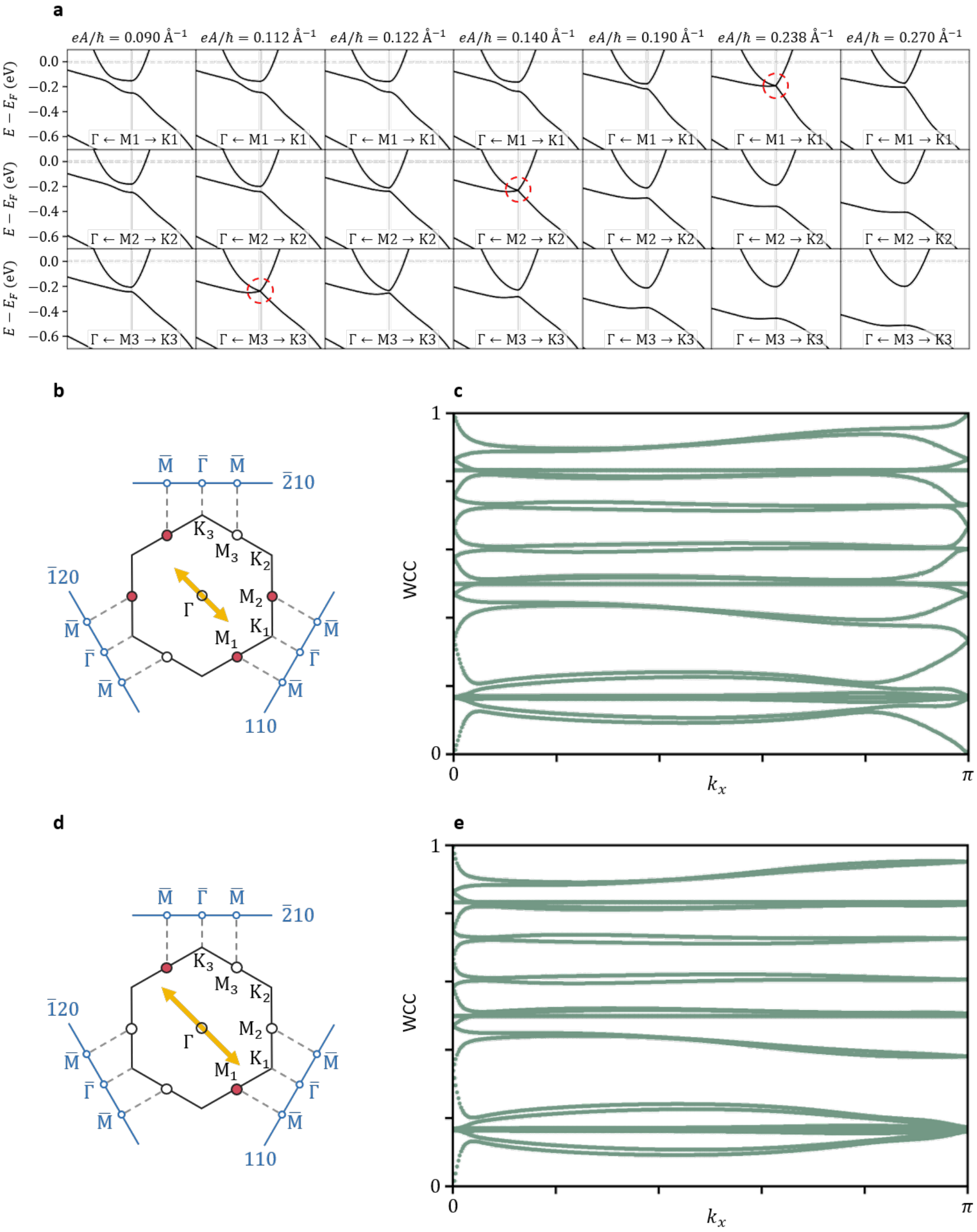

**Figure 3 Sequential lifting of band inversions and reentrant $\mathbb{Z}_2$ transitions under linearly polarized light at a low-symmetry angle ($\theta = 45°$).** (a) Evolution of the bulk Floquet band structure under linearly polarized light with $\theta = 45°$, showing that the three $M$-point band inversions are lifted one by one as the drive amplitude increases: at $M_3$ ($eA/\hbar = 0.112$ Å$^{-1}$), $M_2$ (0.140 Å$^{-1}$), and $M_1$ (0.238 Å$^{-1}$). Red dashed circles mark the critical band-touching points where each band inversion is removed. (b,c) Schematic bulk and edge Brillouin zones and the corresponding WCC evolution for the first intermediate phase ($\nu = 0$), in which one band inversion is removed while two remain. (d,e) Same as in (b,c), but for the second intermediate phase ($\nu = 1$), in which two band inversions are removed and only one remains.

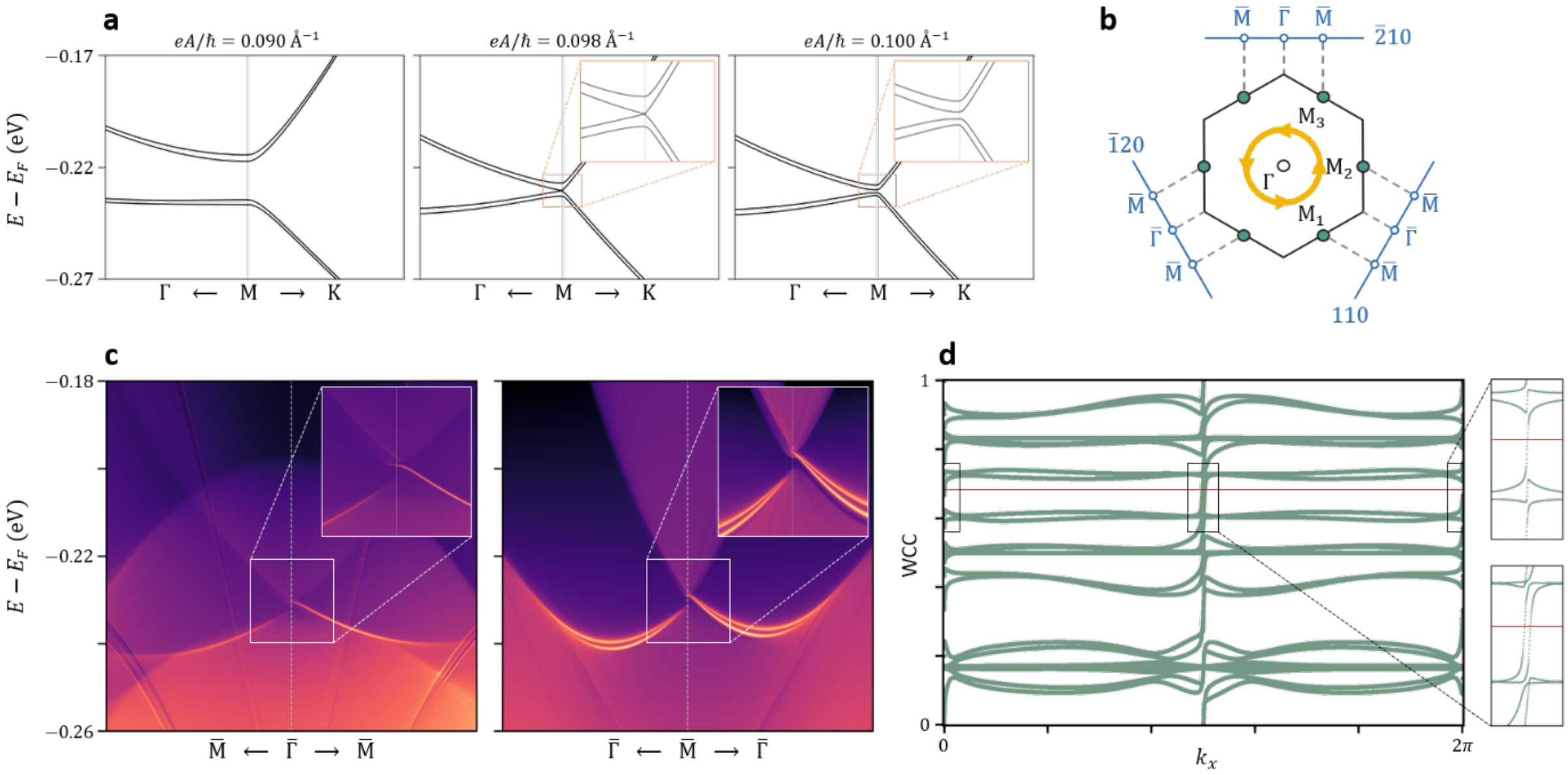

**Figure 4 Chern phase induced by circularly polarized light.** (a) Evolution of the bulk Floquet band structure under circularly polarized driving. The double degeneracy of the inverted bands is first lifted, and with increasing drive amplitude the two split branches are restored sequentially toward the normal band ordering. The insets highlight the gap closing and reopening associated with the first restoration, which produces the intermediate Chern phase. (b) Schematic illustration of the bulk and edge Brillouin zones for this intermediate phase. Because circularly polarized light preserves $C_3$ symmetry, the first restoration occurs simultaneously at all three $M$ points. Green $M$ points indicate the case where only one of the two split branches originating from the originally doubly degenerate inverted bands remains inverted. (c) Edge spectral functions of the intermediate phase, showing one chiral edge state at Γ and two at $M$. (d) WCC evolution with a net winding of three, confirming $|C| = 3$; its direction determines the sign of $C$. Panels (c,d) use $eA/\hbar = 0.100$ Å$^{-1}$ and $\Delta\phi = -\pi/2$ (counterclockwise rotation, $\eta = -1$), with the conventions defined in the Supplementary Methods.

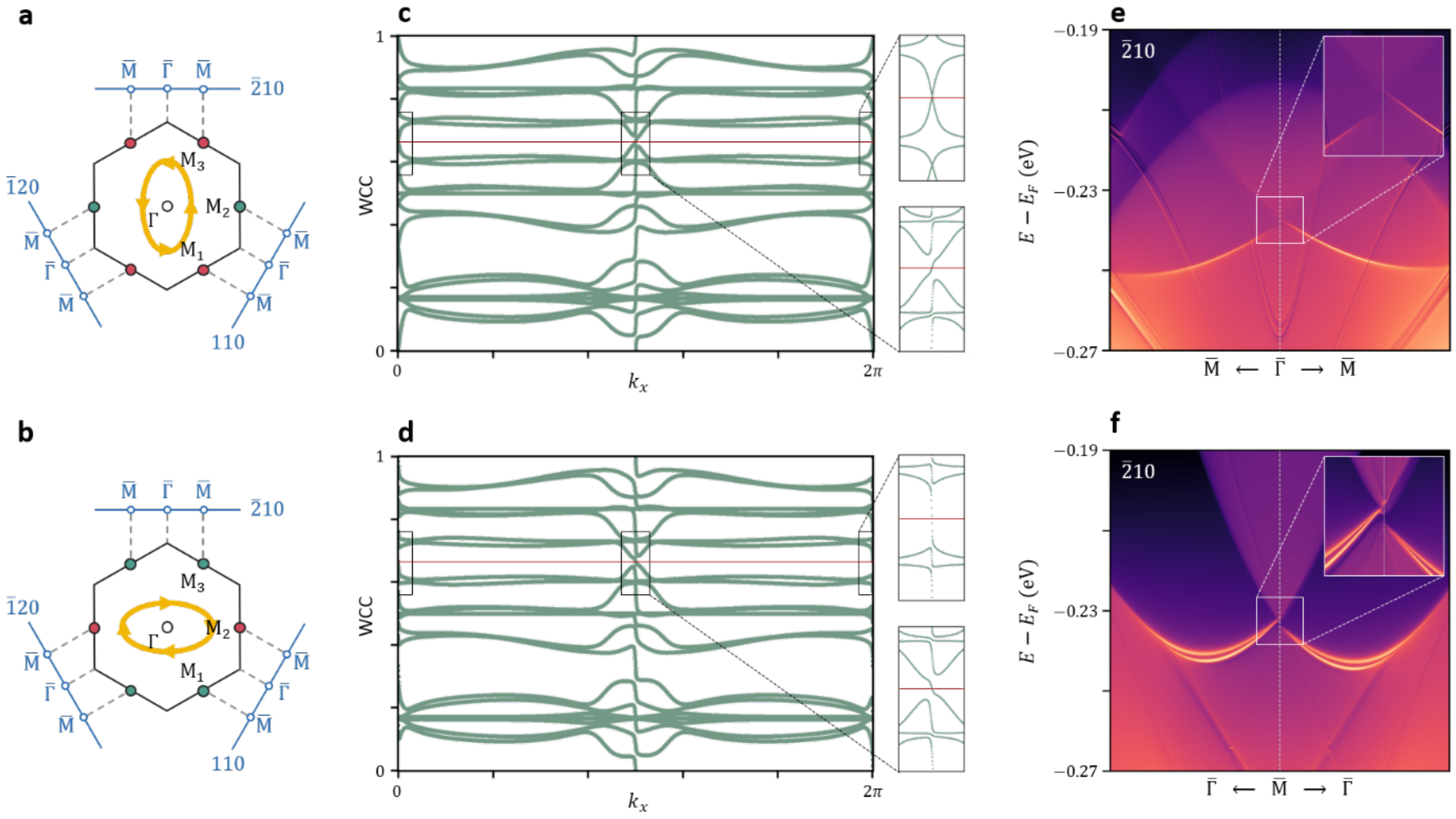

**Figure 5 Manipulation of the Chern number by elliptically polarized light.** (a,b) Schematic bulk and edge Brillouin zones for Floquet phases generated under elliptically polarized driving with in-plane polarization angles $\theta = 0°$ and $\theta = 90°$, respectively. The yellow ellipse indicates the polarization ellipse and its handedness. Red $M$ points denote momenta where both branches remain inverted, whereas green $M$ points denote momenta where only one split branch remains inverted. These two configurations realize phases with $|C| = 1$ and $|C| = 2$, respectively. (c,d) WCC evolution for the phases shown in (a) and (b), confirming the corresponding Chern numbers. The opposite winding directions reflect the opposite handedness of the two drives. (e,f) Representative edge spectral functions for the $\bar{2}10$ edge for the $|C| = 1$ and $|C| = 2$ phases, respectively. In (e), one chiral edge state appears at $\Gamma$, whereas in (f) two chiral edge states appear at $M$. The opposite slopes of the chiral dispersions reflect the opposite signs of the corresponding Chern numbers. Detailed edge-state distributions for all edge orientations are shown in Supplementary Figs. S4 and S5. Panels (a,c,e) use $eA/\hbar = 0.0841$ $Å^{-1}$, $\theta = 0°$, and $\Delta\phi = -\pi/2$, whereas panels (b,d,f) use $eA/\hbar = 0.0907$ $Å^{-1}$, $\theta = 90°$, and $\Delta\phi = +\pi/2$. Both drives have a major-to-minor-axis amplitude ratio of 2:1. Polarization conventions are defined in the Supplementary Methods.

| Optical control parameter | Effect on Floquet band structure | Topological consequence |
| --- | --- | --- |
| Overall drive amplitude<br>$eA/\hbar$ | Tunes and removes inverted gaps | Drives transitions between topological phases |
| Azimuthal orientation<br>$\theta$ | Controls anisotropic dressing of symmetry-related band inversions | Selects the transition pathway |
| Signed ellipticity<br>$\eta = \mathrm{sgn}(\chi)A_{\mathrm{min}}/A_{\mathrm{maj}}$ | Controls Floquet TRS and optical handedness | Distinguishes $\mathbb{Z}_2$ and Chern classifications; $\eta \rightarrow -\eta$ maps $C \rightarrow -C$ |

**Table 1 General framework for Floquet topological engineering in two-dimensional systems with multiple band inversions.** At a fixed photon energy, the optical drive is parameterized by its overall amplitude, azimuthal orientation, and signed ellipticity. These parameters jointly govern the symmetry of the driven Hamiltonian, the sequence of band-inversion removal, and the resulting topological phases and invariants.

Supporting Information

# Symmetry-selective Floquet engineering of multiple band inversions in two dimensions

Sangmin Lee[1,2], Miyoung Kim[1], Philip Kim[2,3], and Young-Kyun Kwon[3,4,*]

*[1]Department of Materials Science & Engineering and Research Institute of Advanced Materials, Seoul National University, Seoul, 08826, Republic of Korea*

*[2]Department of Physics, Harvard University, Cambridge, MA 02138, USA*

*[3]Department of Physics and International Research Institute for Quantum Materials, Kyung Hee University, Seoul, 02447, Republic of Korea*

*[4]Department of Information Display and Research Institute for Basic Sciences, Kyung Hee University, Seoul, 02447, Republic of Korea*

**Corresponding author. E-mail: ykkwon@khu.ac.kr*

This Supporting Information describes the computational methods and the Floquet–Bloch formulation. It derives the condition for generalized Floquet time-reversal symmetry (Floquet TRS) and shows why reversing optical handedness reverses the sign of the Chern number. The figures present additional band structures, the evolution of Wannier charge centers (WCCs), and edge spectra.

## Supplementary Methods

### *Density functional calculations*

Structural relaxations and electronic-structure calculations were performed within density functional theory using the Vienna ab initio simulation package (VASP) [S1]. The electronic wavefunctions were expanded in a plane-wave basis with a kinetic-energy cutoff of 500 eV, and exchange-correlation effects were treated using the Perdew–Burke–Ernzerhof generalized-gradient approximation [S2]. A $19 \times 19 \times 1$ Monkhorst–Pack mesh was used for Brillouin-zone sampling [S3]. A vacuum region of 20 Å was included, and the structure was relaxed until the residual force on each atom and the total-energy change were below 0.01 eV $Å^{-1}$ and $10^{-6}$ eV, respectively. Spin-orbit coupling was included self-consistently in all electronic-structure and topological calculations. Maximally localized Wannier functions were constructed using WANNIER90 [S4]. We used WannierTools [S5] to calculate the WCC spectra and the edge spectral functions from the Wannier Hamiltonian. For semi-infinite systems, we obtained the edge spectral functions with the iterative Green-function method [S6]. A comparison between the DFT and Wannier-interpolated band structures is provided in Supplementary Fig. S7.

### *Floquet Hamiltonian and optical driving*

A Wannier-based tight-binding Hamiltonian was constructed from the WANNIER90 results using orbitals projected onto In s and Te $p_x$, $p_y$, and $p_z$ states. Based on this tight-binding model, the periodically driven system was described within the Floquet formalism by constructing the Hamiltonian in photon space with the block-Toeplitz structure summarized in Supplementary Note 1. In the present calculations, the Floquet Hamiltonian was truncated using the photon-sector cutoff $Q = 1$ ($|q| \leq 1$), where $q$ labels the Fourier harmonic (photon index). Convergence with respect to this cutoff was examined using $Q = 2$ and $3$ at representative points in the $\nu = 0, 1$ and $|C| = 1, 2, 3$ phases. The calculated low-energy band dispersions show close agreement over the plotted momentum paths and energy range, as shown in Supplementary Fig. S8. We used WannierTools to compute Wilson loops for the truncated Sambe Hamiltonian and extracted the topological invariants from the evolution of the WCCs. For $Q = 1$, the reference occupied subspace comprised the 40 lowest eigenstates of the $66 \times 66$ Hamiltonian, separated from the remaining bands by a finite gap throughout the Brillouin zone. This band selection defines the reference filling for the topological analysis. Tracking the same gap at $Q = 2$ and $3$ yielded identical topological invariants, confirming convergence with respect to the photon-sector cutoff.

The time-dependent vector potential was taken as $\boldsymbol{A}(\mathrm{t}) = (A_x \cos(\omega \mathrm{t} + \phi_x), A_y \cos(\omega \mathrm{t} + \phi_y))$, with photon energy $\hbar\omega = 11\ \mathrm{eV}$, unless otherwise noted. For circular and elliptical polarization, the relative phase was $\Delta\phi = \phi_y - \phi_x = \pm\frac{\pi}{2}$, with the sign specifying the optical handedness. Throughout, $\boldsymbol{A}(t)$ denotes the vector potential of the in-plane field acting on the monolayer; its relation to the incident field through Fresnel factors, a substrate, or the angle of incidence is not considered. The light is taken to propagate along $+z$, and all rotation senses are described as viewed from $+z$ looking toward the monolayer. With the $\cos(\omega t + \phi_i)$ convention, $\Delta\phi = -\pi/2$ ($+\pi/2$) corresponds to counterclockwise (clockwise) rotation of the field, i.e., $\chi < 0$ ($\chi > 0$). We specify the drive amplitude by $eA/\hbar$. For elliptical polarization, the major-to-minor-axis amplitude ratio was 2:1 ($|\eta| = 1/2$), and $eA/\hbar$ denotes the major-axis amplitude $eA_{\mathrm{maj}}/\hbar$. Circular polarization corresponds to $|\eta| = 1$. We oriented the field relative to the crystal axes by applying $A(\mathrm{t}) \rightarrow R(\theta)A(\mathrm{t})$, where $R(\theta)$ is the in-plane rotation matrix and $\theta$ is measured counterclockwise from the crystal $x$ axis to the linear polarization axis or the major axis of the ellipse. The two elliptical drives in Fig. 5 differ in amplitude, azimuth, and handedness. For each drive, we reversed only the handedness in Supplementary Fig. S6. For the drive amplitudes used in Figs. 2–5 and Supplementary Figs. S1–S6 ($eA/\hbar$ = 0.080–0.350 $\text{Å}^{-1}$), the peak electric fields and corresponding intensities span 0.88–3.85 V $\text{Å}^{-1}$ and $1.03 \times 10^{13}$–$1.97 \times 10^{14}$ W $\mathrm{cm}^{-2}$, respectively. The results at $\hbar\omega = 11\ \mathrm{eV}$ establish symmetry-selective phase control within an idealized coherent-drive model. Experimental implementation requires assessment of the associated large fields, absorption, photoemission, and carrier scattering; the phase sequence at lower photon energies requires separate verification.

The photon energy $\hbar\omega$ = 11 eV was chosen to exceed the full bandwidth of the 22-band Wannier model ($W \approx 8.0$ eV), as in earlier first-principles studies of off-resonant driving [S7,S8], so that no photon-assisted interband resonance occurs and the Floquet spectrum consists of well-separated replicas; this is the regime in which the $Q = 1$ truncation converges (Supplementary Fig. S8). In this off-resonant regime the dominant effect of a linearly polarized drive is the zeroth-harmonic (time-averaged) renormalization of the hoppings, $t_{mn}(\boldsymbol{R}) \rightarrow t_{mn}(\boldsymbol{R})$ $J_0(e\boldsymbol{A}\cdot\boldsymbol{d}_{mn}/\hbar)$ [S9], which depends on $eA/\hbar$ but not on $\omega$, whereas the leading high-frequency correction $\Sigma_q[H_q, H_{-q}]/q\hbar\omega$ vanishes identically for linear polarization because $H_{-q}$ and $H_q$ differ only by a phase factor. Calculations for linearly polarized light with $\theta = 0°$ at $\hbar\omega = 9$ and 15 eV confirm this weak frequency dependence: the two critical amplitudes remain close to the values of $eA/\hbar = 0.109$ and $0.177$ $Å^{-1}$ obtained at $\hbar\omega = 11$ eV (Supplementary Fig. S9). The critical amplitudes for the symmetry-selective removal of band inversions are therefore expected to be insensitive to $\omega$ as long as the drive remains off-resonant, while the peak field $E_0 = \omega A$ and the intensity scale as $\omega$ and $\omega^2$, respectively; the same $eA/\hbar$ at $\hbar\omega = 1$ eV, for example, would correspond to a field an order of magnitude smaller than the values quoted above. The Floquet-TRS-breaking Chern phases, by contrast, originate from the $O(1/\omega)$ commutator term, so that lower photon energies reduce the amplitude required to reach them. Extending the analysis to photon energies below the bandwidth, where resonances between Floquet replicas appear and absorption, photoemission, and heating must be treated explicitly, is beyond the scope of the present work.

## Supplementary Note 1: Floquet–Bloch formulation

We consider a spatially uniform, time-periodic vector potential $\mathbf{A}(t)$ within the dipole approximation. Under the Peierls substitution, each hopping channel acquires a time-dependent phase,

$$t_{mn}(\mathbf{R}, t) = t_{mn}(\mathbf{R}) \exp\left[i \frac{e}{\hbar} \mathbf{A}(t) \cdot \mathbf{d}_{mn}(\mathbf{R})\right].$$

Here $\mathbf{d}_{mn}(\mathbf{R}) = \mathbf{R} + \mathbf{r}_n - \mathbf{r}_m$ is the displacement associated with hopping from orbital $m$ in the home cell to orbital $n$ in cell $\mathbf{R}$. The driven Hamiltonian is strictly periodic, $H(t + T) = H(t)$ with $T = \frac{2\pi}{\omega}$.

It can therefore be expanded in Floquet harmonics as

$$H(t) = \sum_{q \in \mathbb{Z}} H_q \, e^{iq\omega t}, \qquad H_q = \frac{1}{T} \int_0^T d\,t\, H(t) e^{-iq\omega t}.$$

At the level of a single hopping channel, it is convenient to define the $q$-th Fourier coefficient

$$t_{mn}^{(q)}(\mathbf{R}) = \frac{1}{T} \int_0^T d\,t\, t_{mn}(\mathbf{R}) \exp\left[i \frac{e}{\hbar} \mathbf{A}(t) \cdot \mathbf{d}_{mn}(\mathbf{R})\right] e^{-iq\omega t}.$$

The corresponding Bloch-space harmonic has matrix elements

$$H_{q,mn}(\mathbf{k}) = \sum_{\mathbf{R}} t_{mn}^{(q)}(\mathbf{R}) e^{i\mathbf{k}\cdot\mathbf{R}}.$$

Floquet theory recasts the time-dependent Schrödinger equation as an eigenvalue problem for the Floquet operator

$$\mathcal{H}_F(t) = H(t) - i\hbar\, \partial_t.$$

Using the Sambe basis functions $e^{iq\omega t}$ with photon index $q \in \mathbb{Z}$, the matrix elements are

$$\mathcal{H}_{F,pq}(\mathbf{k}) = H_{p-q}(\mathbf{k}) + q\hbar\omega\, \delta_{pq}.$$

Because the off-diagonal coupling depends only on $p - q$, the Floquet Hamiltonian has a block-Toeplitz structure in photon space. In practice one truncates the photon sectors symmetrically to $|q| \leq Q$, which yields a finite matrix of dimension $(2Q + 1)N$ for a static Wannier model with $N$ orbitals. The calculations reported in the main text retain the central sector and the two adjacent photon sectors ($|q| \leq 1$). For illustration, in the case $Q = 2$ the truncated Floquet Hamiltonian reads

$$\mathcal{H}_F^{(Q=2)}(\mathbf{k}) = \begin{pmatrix} H_0(\mathbf{k}) - 2\hbar\omega & H_{-1}(\mathbf{k}) & H_{-2}(\mathbf{k}) & 0 & 0 \\ H_1(\mathbf{k}) & H_0(\mathbf{k}) - \hbar\omega & H_{-1}(\mathbf{k}) & H_{-2}(\mathbf{k}) & 0 \\ H_2(\mathbf{k}) & H_1(\mathbf{k}) & H_0(\mathbf{k}) & H_{-1}(\mathbf{k}) & H_{-2}(\mathbf{k}) \\ 0 & H_2(\mathbf{k}) & H_1(\mathbf{k}) & H_0(\mathbf{k}) + \hbar\omega & H_{-1}(\mathbf{k}) \\ 0 & 0 & H_2(\mathbf{k}) & H_1(\mathbf{k}) & H_0(\mathbf{k}) + 2\hbar\omega \end{pmatrix}.$$

The diagonal blocks are shifted by the photon energy, while the off-diagonal blocks are the harmonic couplings $H_{p-q}(\mathbf{k})$.

## Supplementary Note 2: Phase difference and Floquet TRS

The physical time-reversal operator $\Theta$ is antiunitary and satisfies $\Theta i \Theta^{-1} = -i$. For a periodically driven system, time reversal acts as $t \mapsto -t$, and one should also allow for a constant shift of the time origin because such a shift is merely a Floquet gauge choice. The appropriate notion of Floquet TRS is therefore

$$\Theta H(\mathbf{k}, t) \Theta^{-1} = H(-\mathbf{k}, -t + \tau_0)$$

for some constant $\tau_0$. If such a shift exists, the driven system is time-reversal symmetric in the Floquet sense; otherwise, the drive breaks Floquet TRS.

For minimal coupling implemented through the Peierls phase, the vector potential is odd under time reversal, $\mathbf{A}(t) \mapsto -\mathbf{A}(-t)$. A necessary, and in the present dipole/Peierls setting effectively sufficient, condition is therefore

$$-\mathbf{A}(t) = \mathbf{A}(-t + \tau_0).$$

In other words, the time-reversed waveform must be recoverable from the original drive by a simple shift of the time origin.

We now consider a spatially uniform in-plane drive with independent phases in the two Cartesian components,

$$A_x(t) = A_x \cos(\omega t + \phi_x), \qquad A_y(t) = A_y \cos(\omega t + \phi_y),$$

and define the phase difference

$$\Delta\phi = \phi_y - \phi_x.$$

The condition above must hold for both components with the same shift $\tau_0$. Component by component, one obtains

$$-A_\mu \cos(\omega t + \phi_\mu) = A_\mu \cos(-\omega t + \omega \tau_0 + \phi_\mu), \qquad \mu = x, y.$$

This is equivalent to

$$\omega t + \phi_\mu + \pi \equiv -(-\omega t + \omega \tau_0 + \phi_\mu) \ (\text{mod } 2\pi).$$

Because the same $\tau_0$ must satisfy this relation for both $\mu = x$ and $\mu = y$, one finds

$$2(\phi_x - \phi_y) \equiv 0 \ (\text{mod } 2\pi),$$

or, equivalently,

$$\Delta\phi = m\pi, \qquad m \in \mathbb{Z}.$$

Thus, a Floquet-gauge time shift $\tau_0$ exists if and only if the component phases are equal or opposite. This is precisely the condition for linearly polarized driving, possibly after a rotation of the polarization axis. If $\Delta\phi \neq m\pi$, no such shift can restore Floquet TRS. If one of the two amplitudes vanishes ($A_x A_y = 0$), $\Delta\phi$ is undefined but the drive is linearly polarized along a Cartesian axis and the condition is satisfied trivially. The general statement is therefore that Floquet TRS is preserved if and only if $A_x A_y \sin(\Delta\phi) = 0$, which reduces to $\Delta\phi = m\pi$ when $A_x A_y \neq 0$.

A compact way to encode the same distinction is through the time-reversal-odd pseudoscalar

$$(\mathbf{A} \times \dot{\mathbf{A}})_z = -\omega A_x A_y \sin(\Delta\phi),$$

which measures the sense of rotation of the in-plane field. It is therefore natural to define the handedness parameter

$$\chi = A_x A_y \sin(\Delta\phi).$$

One then has $\chi = 0$ precisely when $A_x A_y \sin(\Delta\phi) = 0$, i.e., for $\Delta\phi = m\pi$ or for a vanishing component, corresponding to time-reversal-compatible linear polarization, whereas $\chi \neq 0$ for elliptic or circular polarization. Reversing the handedness of the drive sends $\Delta\phi \mapsto -\Delta\phi$ and therefore $\chi \mapsto -\chi$.

## Supplementary Note 3: Handedness reversal and the sign of the Chern number

Let $H_\chi(\mathbf{k}, t)$ denote the driven Hamiltonian for incident light with handedness $\chi$, and define the corresponding Floquet operator as

$$\mathcal{H}_{F,\chi}(t) = H_\chi(\mathbf{k}, t) - i\hbar\, \partial_t.$$

For normally incident light propagating along $+\hat{\mathbf{z}}$, reversing the handedness of the in-plane drive is physically equivalent to applying time reversal to the driving protocol. This can be expressed as the existence of a constant time shift $\tau_h$ such that

$$\Theta H_\chi(\mathbf{k}, t) \Theta^{-1} = H_{-\chi}(-\mathbf{k}, -t + \tau_h).$$

Importantly, this relation does not imply that $H_\chi$ itself preserves Floquet TRS. Rather, it states that the driving protocol with handedness $-\chi$ is the time-reversed counterpart of that with handedness $+\chi$.

We now define an antiunitary operator in Sambe space by

$$\left(\tilde{\Theta}_{\tau_h} u\right)(t) \equiv \Theta u(-t + \tau_h).$$

Since $\Theta$ is antiunitary and the time transformation $t \mapsto -t + \tau_h$ introduces no additional complex phase, the Sambe-space operator defined above is also antiunitary.

Applying it to the Floquet operator gives

$$\tilde{\Theta}_{\tau_h}\, \mathcal{H}_{F,\chi}(\mathbf{k})\, \tilde{\Theta}_{\tau_h}^{-1} = \mathcal{H}_{F,-\chi}(-\mathbf{k}).$$

This relation is exact for the full Sambe Hamiltonian and remains valid under a symmetric photon truncation $|q| \leq Q$, up to the usual boundary effects associated with truncation. In Fourier-block language, the same statement can be written as

$$\Theta H_{\chi,q}(\mathbf{k})\Theta^{-1} = e^{iq\omega\tau_h} H_{-\chi,q}(-\mathbf{k}), \qquad q \in \mathbb{Z},$$

which guarantees that the block-Toeplitz structure is mapped consistently between drives of opposite handedness.

Assume that a direct gap isolates the occupied Floquet bands throughout the Brillouin zone. We can then use the truncated Sambe spectrum or, in the off-resonant regime, an effective static Hamiltonian to define the occupied-band projector $P_\chi(\mathbf{k})$.

The antiunitary transformation maps the two occupied subspaces onto each other, giving

$$P_{-\chi}(\mathbf{k}) = \tilde{\Theta}_{\tau_h} P_\chi(-\mathbf{k}) \tilde{\Theta}_{\tau_h}^{-1}.$$

The Chern number of a multi-band occupied subspace can be written in the gauge-invariant projector form

$$C(\chi) = \frac{i}{2\pi} \int_{\mathrm{BZ}} \mathrm{Tr}\left(P_\chi \, dP_\chi \wedge dP_\chi\right) = \frac{i}{2\pi} \int_{\mathrm{BZ}} d^2k \, \mathrm{Tr}\left[P_\chi \left[\partial_{k_x} P_\chi, \partial_{k_y} P_\chi\right]\right].$$

We also define the Chern-density integrand

$$\mathcal{I}_\chi(\mathbf{k}) \equiv i \, \mathrm{Tr}\left[P_\chi(\mathbf{k}) \left[\partial_{k_x} P_\chi(\mathbf{k}), \partial_{k_y} P_\chi(\mathbf{k})\right]\right], \qquad C(\chi) = \frac{1}{2\pi} \int_{\mathrm{BZ}} d^2k \, \mathcal{I}_\chi(\mathbf{k}).$$

Using the projector relation together with the chain rule, one finds

$$\partial_{k_\mu} P_{-\chi}(\mathbf{k}) = -\tilde{\Theta}_{\tau_h} \left(\partial_{k_\mu} P_\chi(-\mathbf{k})\right) \tilde{\Theta}_{\tau_h}^{-1}.$$

The commutator therefore transforms covariantly, while the prefactor $i$ changes sign under antiunitary conjugation. As a result, the curvature density is odd under handedness reversal,

$$\mathcal{I}_{-\chi}(\mathbf{k}) = -\mathcal{I}_\chi(-\mathbf{k}).$$

Integrating over the Brillouin zone and changing variables $\mathbf{k} \mapsto -\mathbf{k}$ immediately yields

$$C(\chi) = -C(-\chi).$$

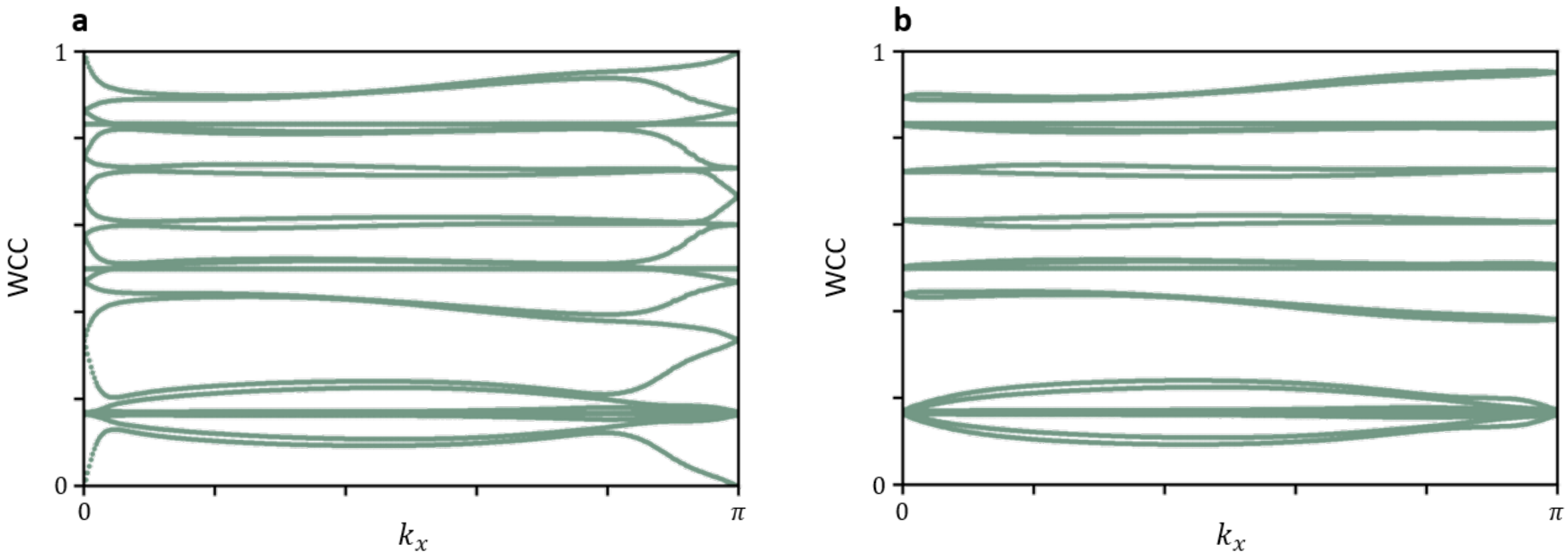

**Supplementary Figure S1** WCC evolution for the two topologically trivial ($\nu = 0$) phases under linearly polarized light with $\theta = 0°$. Here $\theta = 0°$ corresponds to linear polarization parallel to the $x$ axis of Fig. 1(a), i.e., perpendicular to the $\bar{2}10$ edge. (a) WCC evolution at $eA/\hbar = 0.130\ \text{Å}^{-1}$, corresponding to the intermediate trivial ($\nu = 0$) phase with inverted gaps at two $\mathrm{M}$ points. (b) WCC evolution at $eA/\hbar = 0.210\ \text{Å}^{-1}$, corresponding to the fully trivial ($\nu = 0$) phase in which all three band inversions have been removed. The amplitudes correspond to the third and fifth columns of Fig. 2(a), respectively. In both panels, the WCCs cross a reference line an even number of times over half the Brillouin zone.

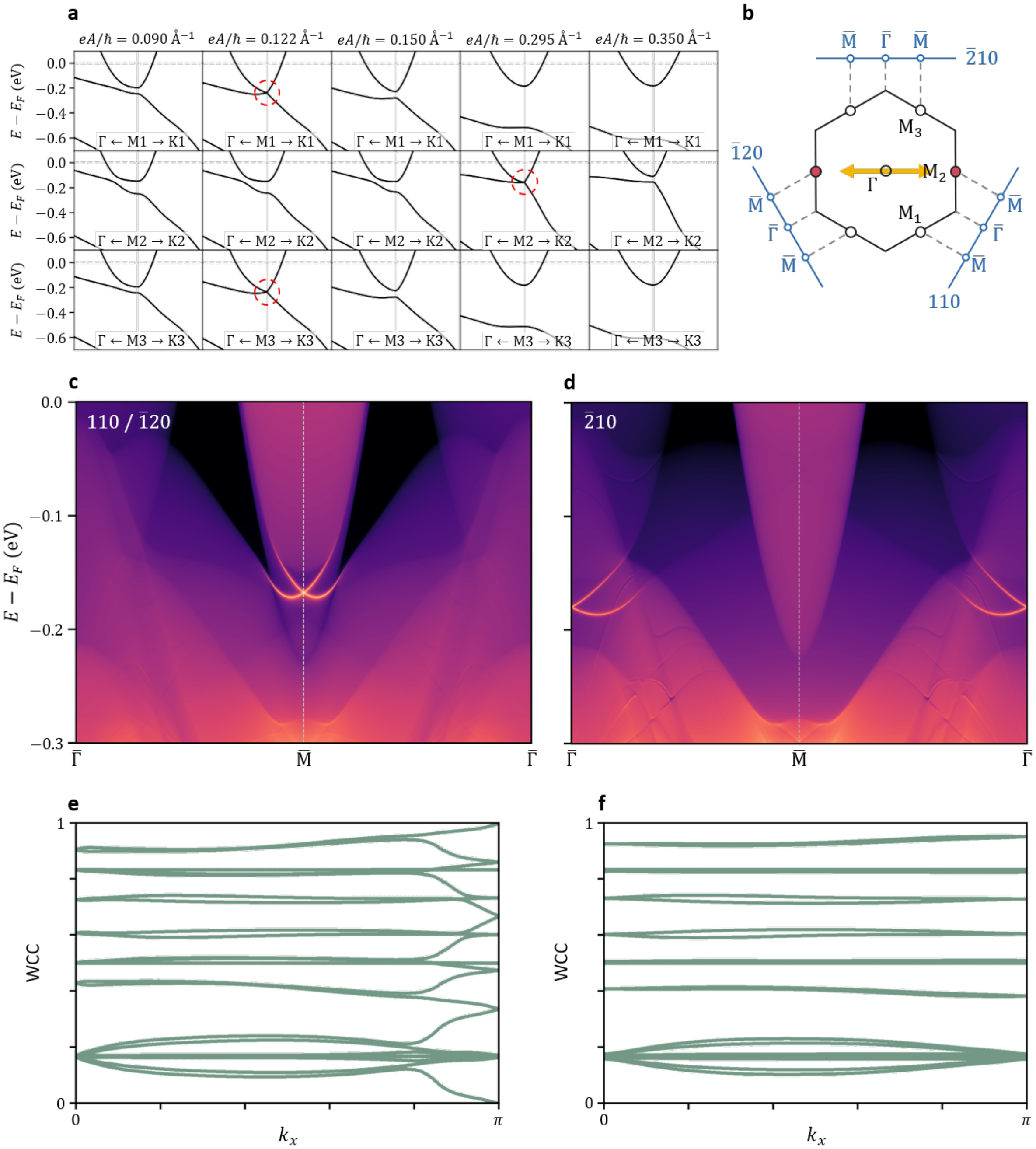

**Supplementary Figure S2** Floquet bands and edge states under linear polarization at $\theta = 90°$. (a) Bulk bands for the field along the $y$ axis. The gaps at $M_1$ and $M_3$ close together at $eA/\hbar = 0.122$ Å$^{-1}$. The gap at $M_2$ closes at 0.295 Å$^{-1}$. Red dashed circles mark the gap closings. (b) Bulk and edge Brillouin zones for the intermediate phase, with only $M_2$ inverted. (c,d) Edge spectral functions for the $110/\bar{1}20$ and $\bar{2}10$ edges, respectively. (e,f) WCC evolution in the intermediate ($\nu = 1$) and final ($\nu = 0$) phases, respectively.

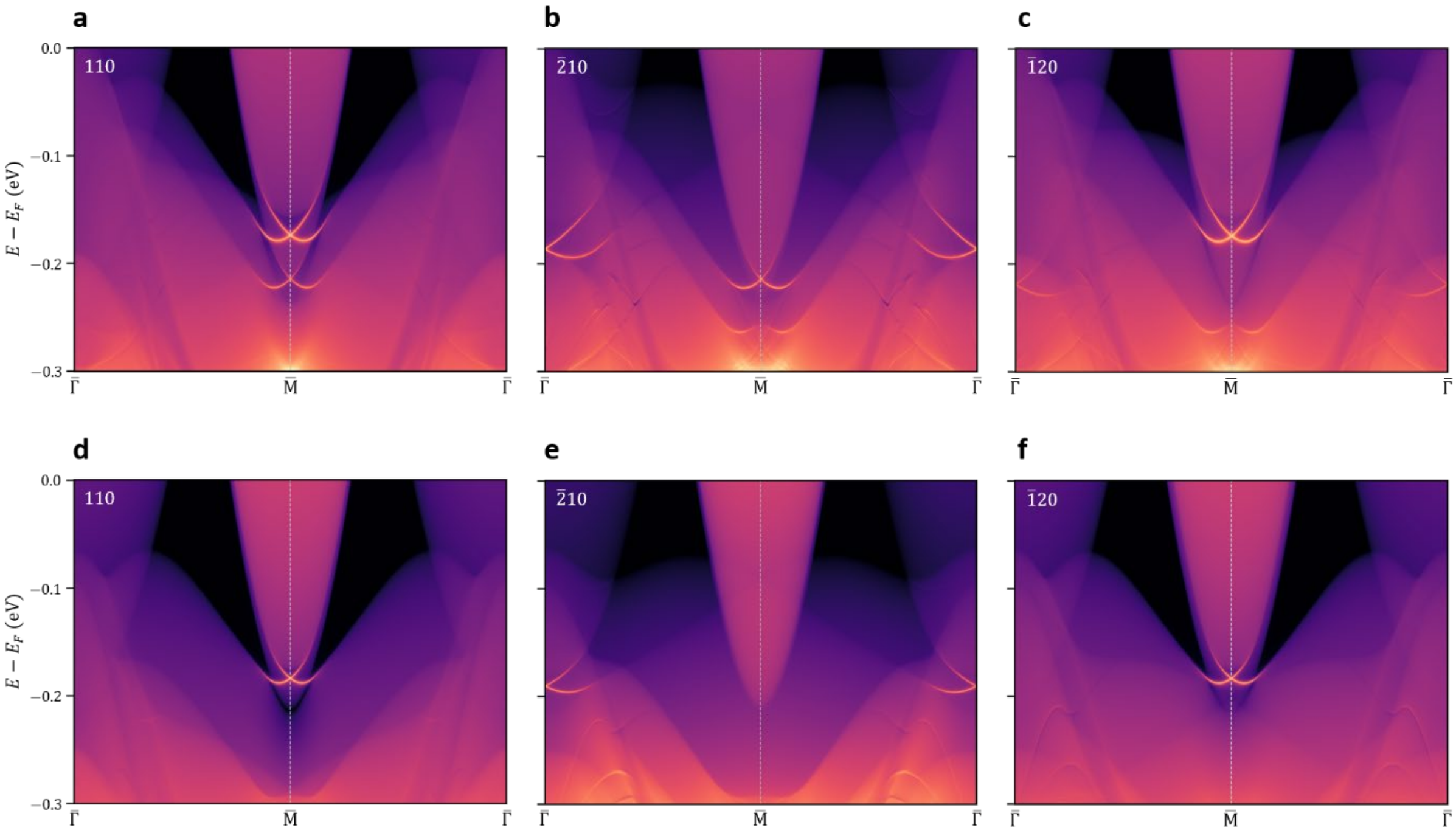

**Supplementary Figure S3** Edge spectra under linearly polarized light at $\theta = 45°$. (a–c) First intermediate phase [Fig. 3(b,c), $\nu = 0$]. The spectra are shown for the $110$, $\bar{2}10$ and $\bar{1}20$ edges, respectively. (d–f) Second intermediate phase [Fig. 3(d,e), $\nu = 1$], with the edges in the same order. The number of inversion-derived edge-state pairs decreases from two to one as the system returns to the nontrivial phase.

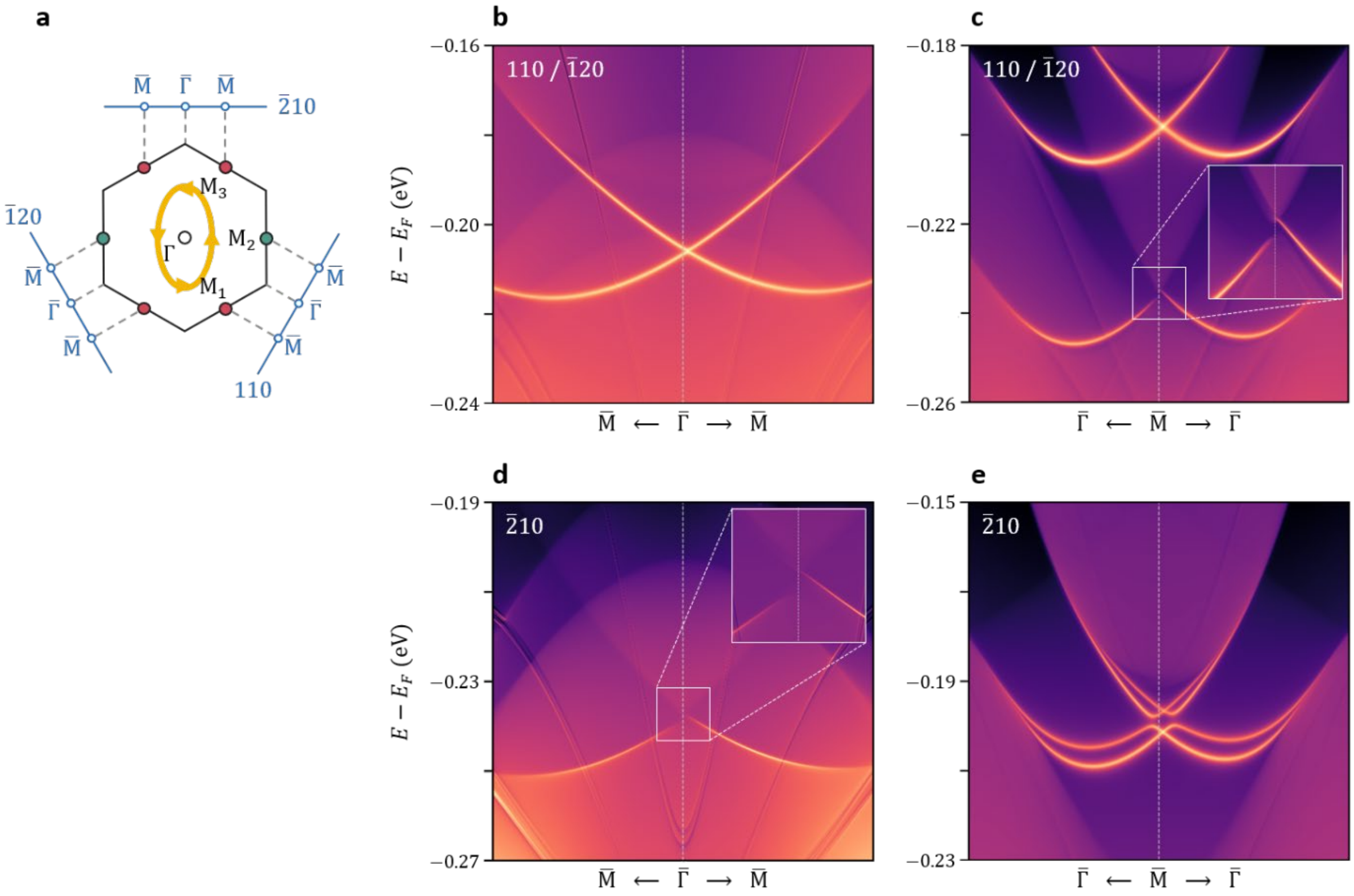

**Supplementary Figure S4** Edge spectra for the $|C| = 1$ phase in Fig. 5(a). (a) Bulk and projected edge Brillouin zones. The elliptical drive has a 2:1 axis ratio, $eA/\hbar = 0.0841$ $Å^{-1}$, $\theta = 0°$, and $\Delta\phi = -\pi/2$, giving $C = +1$. (b,c) Edge spectral functions for the $110/\bar{1}20$ edges near $\bar{\Gamma}$ and $\bar{M}$, respectively. (d,e) Corresponding spectra for the $\bar{2}10$ edge. In this $|C| = 1$ phase, the $110$ and $\bar{1}20$ edges host one chiral edge state at $\bar{M}$, whereas the $\bar{2}10$ edge hosts one chiral edge state at $\bar{\Gamma}$.

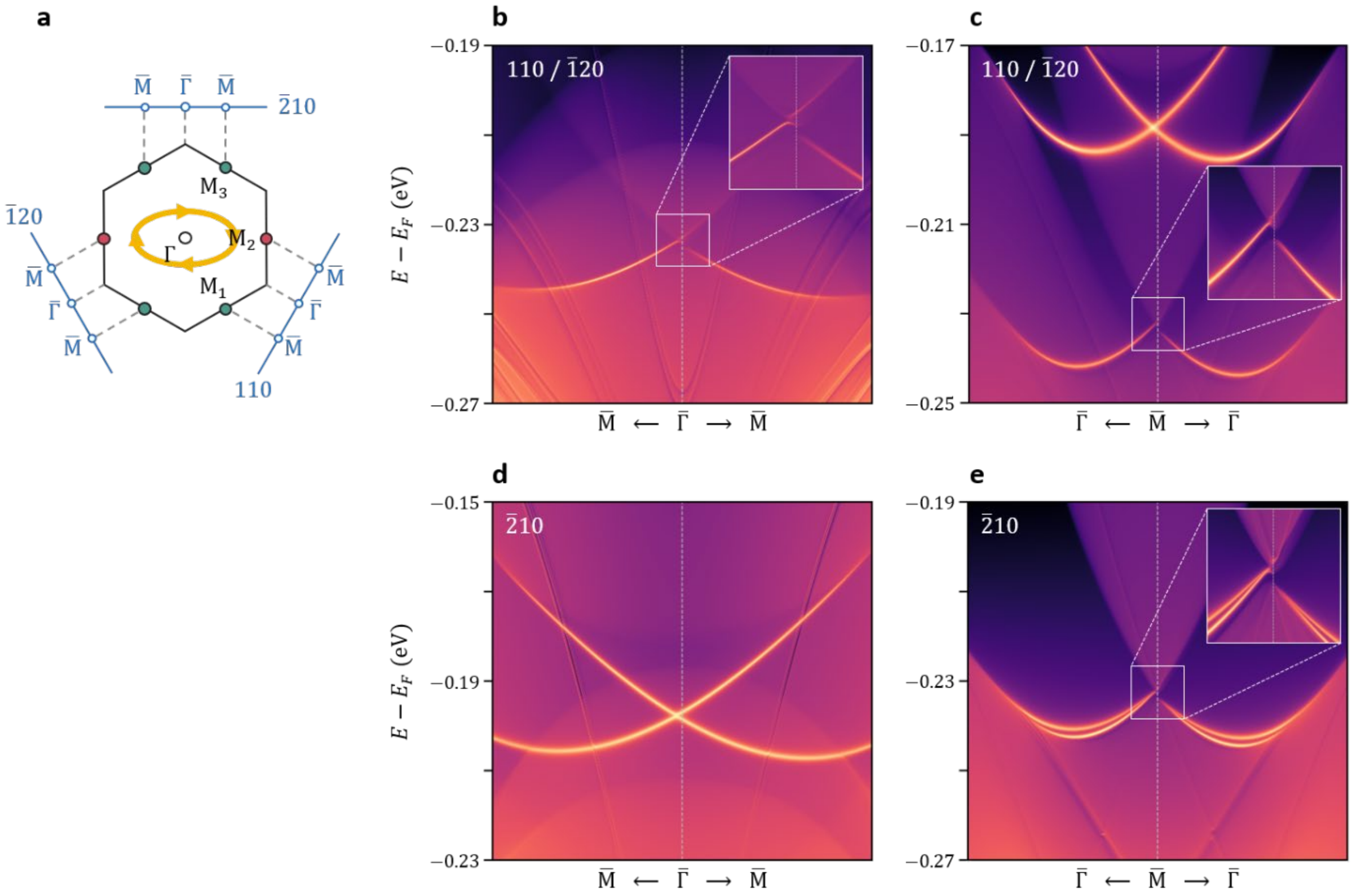

**Supplementary Figure S5** Edge spectra for the $|C| = 2$ phase in Fig. 5(b). (a) Bulk and projected edge Brillouin zones. The elliptical drive has a 2:1 axis ratio, $eA/\hbar = 0.0907$ $Å^{-1}$, $\theta = 90°$, and $\Delta\phi = +\pi/2$, giving $C = -2$. (b,c) Edge spectral functions for the $110/\bar{1}20$ edges near $\bar{\Gamma}$ and $\bar{M}$, respectively. (d,e) Corresponding spectra for the $\bar{2}10$ edge. In this $|C| = 2$ phase, the $110$ and $\bar{1}20$ edges host one chiral edge state at $\bar{\Gamma}$ and another at $\bar{M}$, whereas the $\bar{2}10$ edge hosts two chiral edge states at $\bar{M}$.

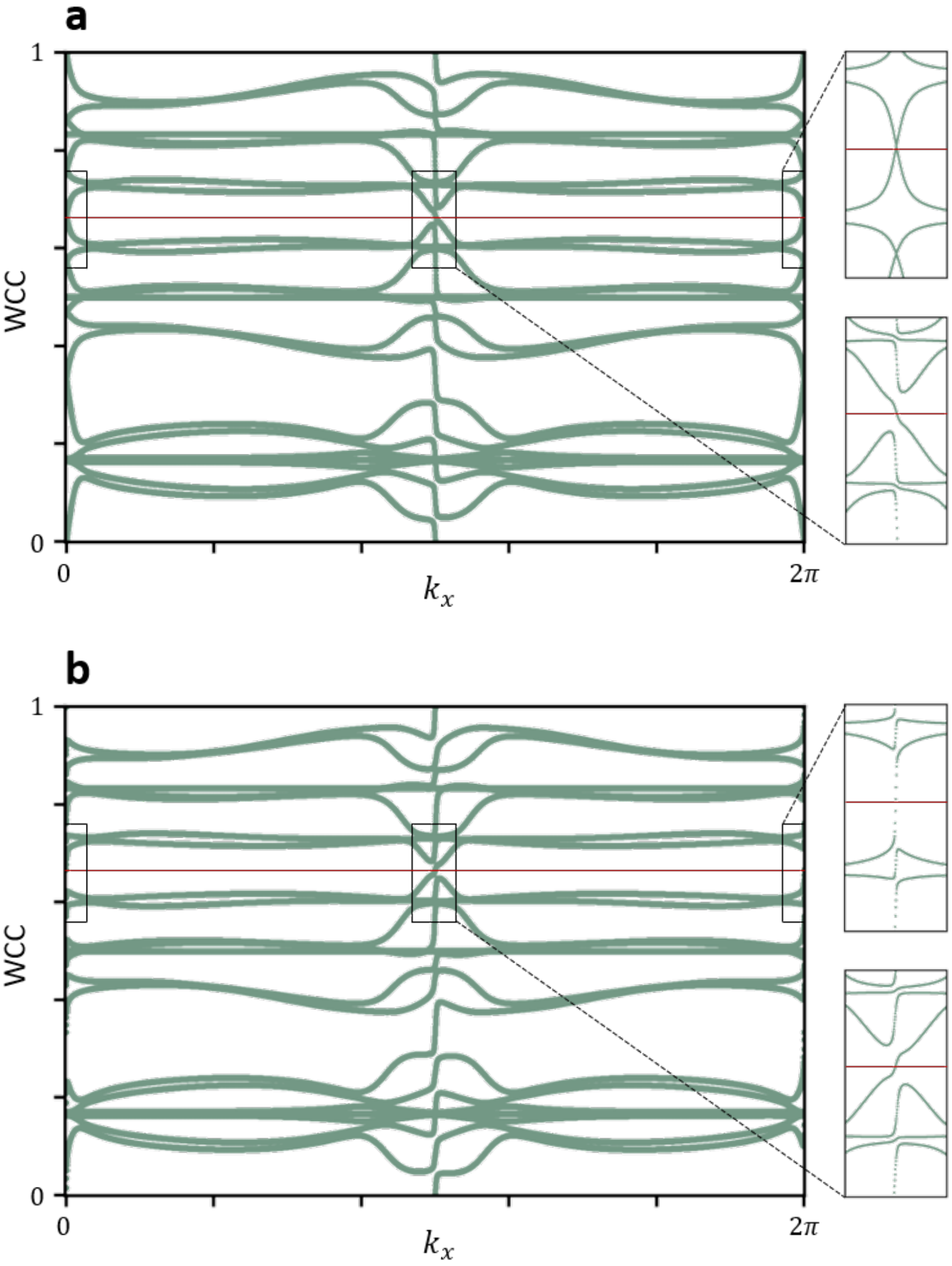

**Supplementary Figure S6** Effect of reversing optical handedness on the WCC winding. Each panel uses the corresponding drive in Fig. 5(a,b) with only the sign of $\Delta\phi$ reversed. (a) $eA/\hbar = 0.0841$ $Å^{-1}$, $\theta = 0°$, and $\Delta\phi = +\pi/2$, yielding $C = -1$. (b) $eA/\hbar = 0.0907$ $Å^{-1}$, $\theta = 90°$, and $\Delta\phi = -\pi/2$, yielding $C = +2$. Both drives have a 2:1 major-to-minor-axis amplitude ratio. The WCCs wind in the opposite directions to those in Fig. 5(c,d), respectively. The enlarged views on the right show the crossings of the red reference lines.

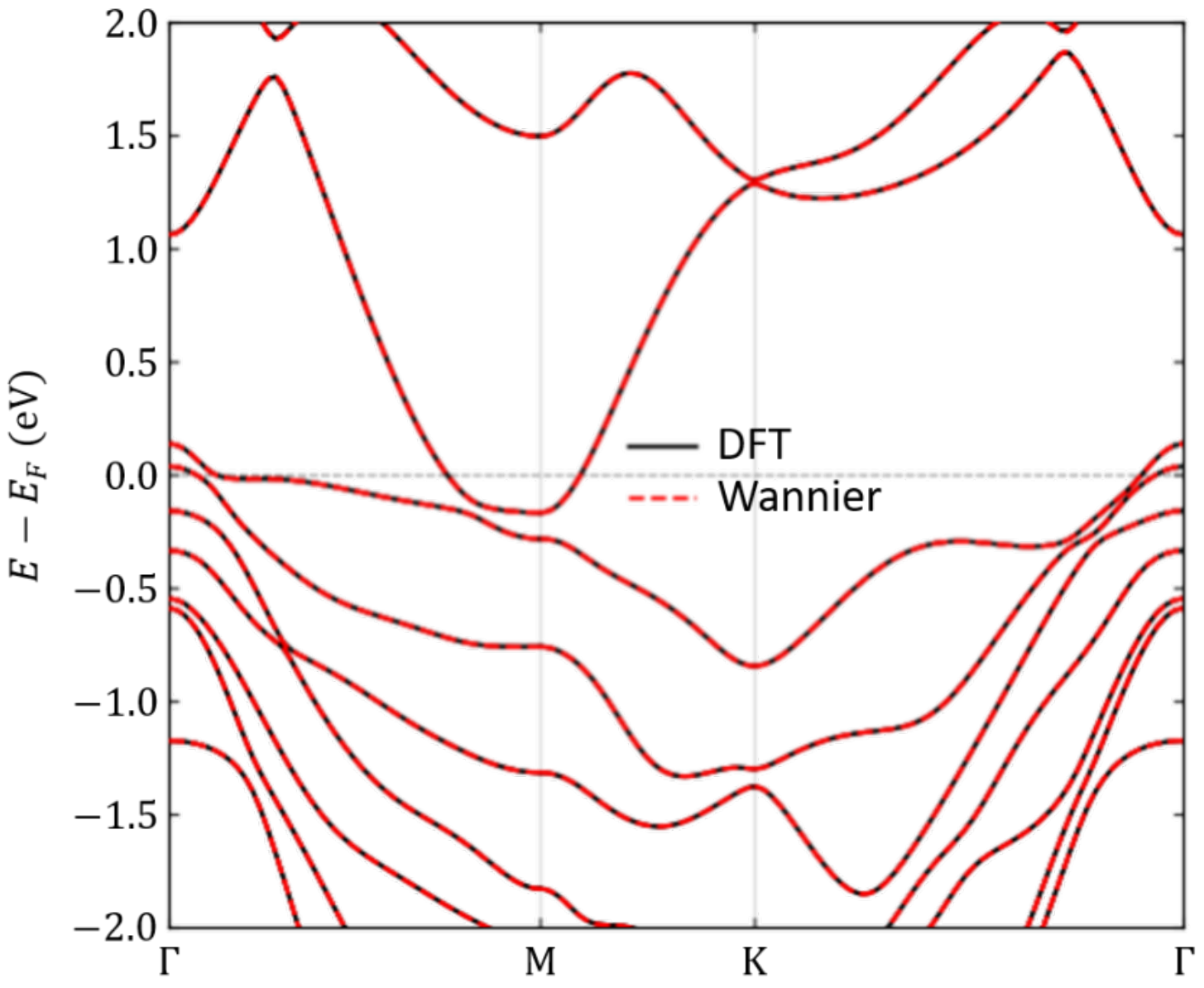

**Supplementary Figure S7** Comparison of DFT and Wannier-interpolated band structures. Band structures of the quintuple-layer $In_2Te_3$ monolayer obtained from DFT (black solid lines) and Wannier interpolation (red dashed lines). Spin–orbit coupling is included in both calculations.

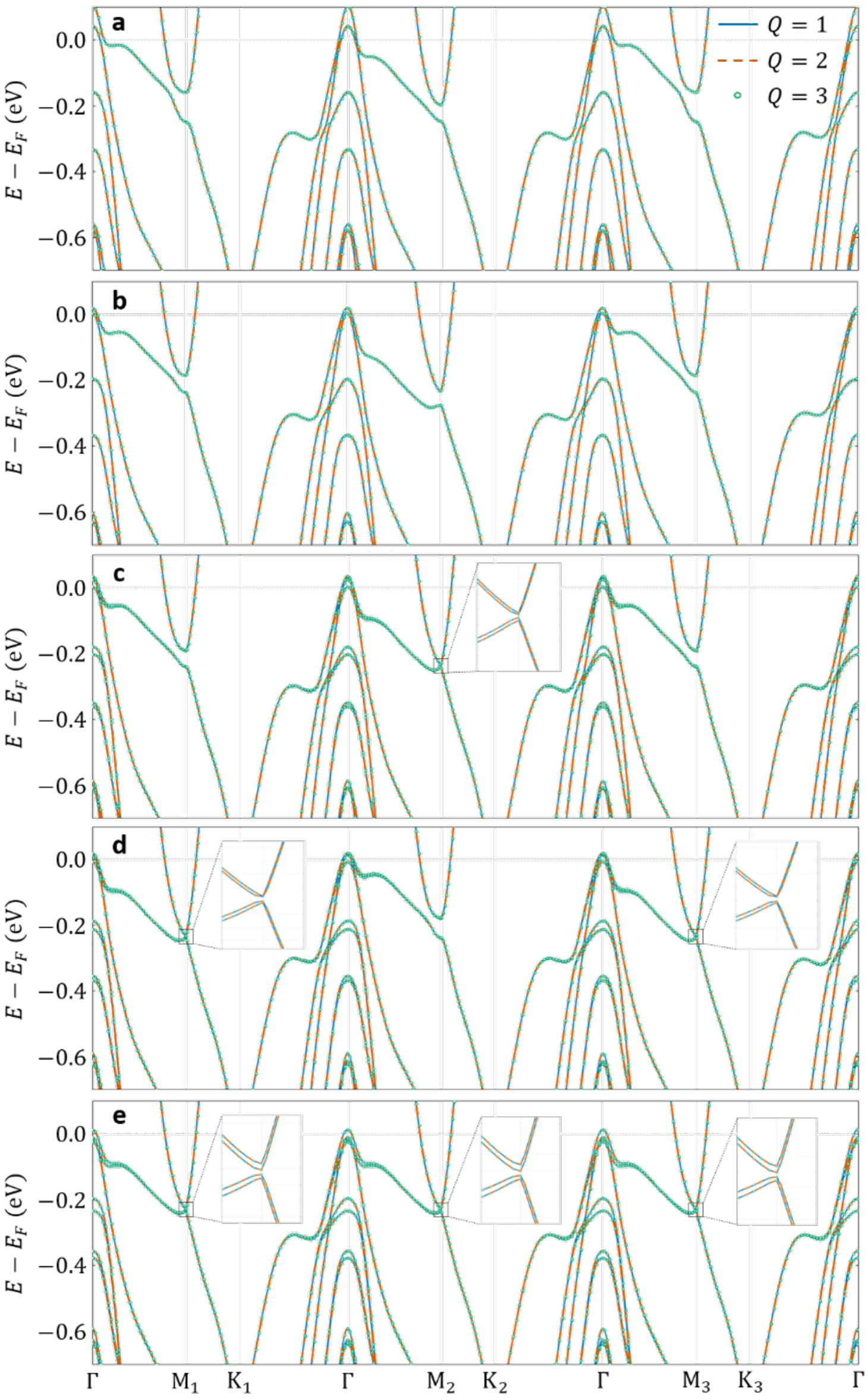

**Supplementary Figure S8** Convergence of Floquet bands with the photon-sector cutoff. The calculations use $Q = 1$ (blue solid lines), $Q = 2$ (orange dashed lines), and $Q = 3$ (green open circles) and retain harmonics $|q| \leq Q$. The panels show **(a)** $\nu = 1$ for linear polarization at $\theta = 0°$ and $eA/\hbar = 0.080\ \text{Å}^{-1}$; **(b)** $\nu = 0$ for linear polarization at $\theta = 0°$ and $eA/\hbar = 0.130\ \text{Å}^{-1}$; **(c)** $|C| = 1$ for elliptical polarization at $\theta = 0°$ and $eA/\hbar = 0.0841\ \text{Å}^{-1}$; **(d)** $|C| = 2$ for elliptical polarization at $\theta = 90°$ and $eA/\hbar = 0.0907\ \text{Å}^{-1}$; and **(e)** $|C| = 3$ for circular polarization at $eA/\hbar = 0.100\ \text{Å}^{-1}$. The major-to-minor-axis amplitude ratio in (c,d) is 2:1, and the photon energy is $\hbar\omega = 11\ \text{eV}$ throughout. The dispersions agree for all three cutoffs, including in the regions enlarged in (c–e).

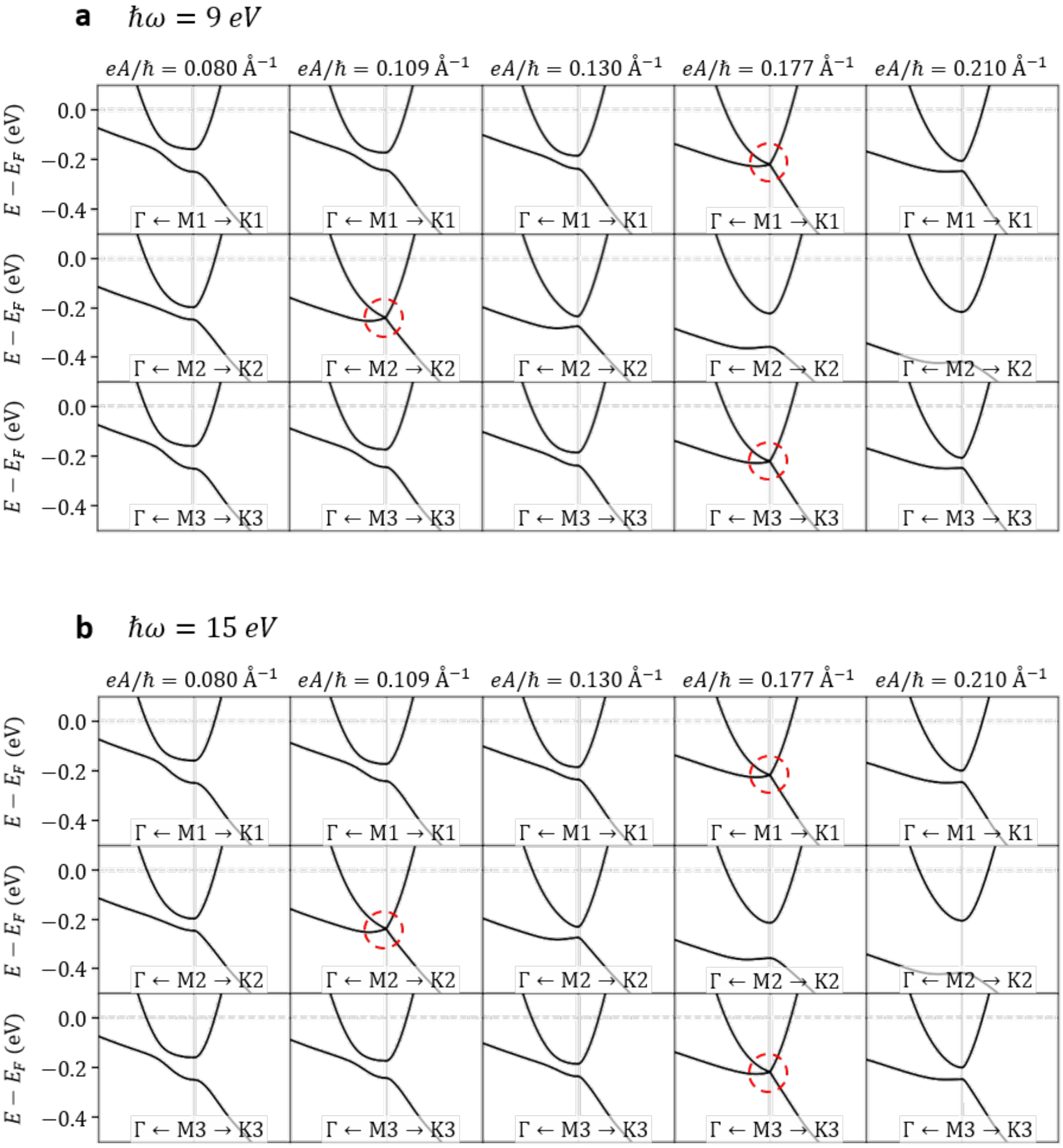

**Supplementary Figure S9** Photon-energy dependence of the critical amplitudes for linear polarization. Bulk Floquet bands at $\theta = 0°$ for (a) $\hbar\omega = 9$ eV and (b) $\hbar\omega = 15$ eV. The dispersions follow the $\Gamma \leftarrow M_i \rightarrow K_i$ paths for the three symmetry-related $M$ points as the drive amplitude $eA/\hbar$ increases. Red dashed circles mark the gap closings. At both photon energies, the gaps close near the 11 eV thresholds of 0.109 and 0.177 $Å^{-1}$ [Fig. 2(a)].

# Supplementary References